\documentclass[aps,pra,10pt,reprint,superscriptaddress,longbibliography,floatfix]{revtex4-2}
\usepackage{mathtools,amssymb,bm,booktabs,graphicx}
\usepackage{xcolor}
\usepackage[hidelinks]{hyperref}
\newtheorem{theorem}{Theorem}
\newtheorem{proposition}[theorem]{Proposition}
\newtheorem{corollary}[theorem]{Corollary}

\newcommand{\Hil}{\mathcal H}
\newcommand{\States}{\mathcal D}
\newcommand{\Rot}{\mathcal G}
\newcommand{\Tr}{\operatorname{Tr}}
\newcommand{\Var}{\operatorname{Var}}
\newcommand{\id}{\mathbb I}
\newcommand{\iu}{\mathrm i}
\newcommand{\tA}{\widetilde A_\rho}
\newcommand{\tB}{\widetilde B_\rho}
\hypersetup{
	colorlinks=true,
	linkcolor=blue,
	citecolor=blue,
	urlcolor=blue,
	filecolor=blue
}

\begin{document}
	
	\title{ Robust bounds on variance products under restricted unitary control}
	
	\author{Xiaoli Hu}
	\email{xiaolihumath@163.com}
	\affiliation{School of Artificial Intelligence, Jianghan University, Wuhan 430056, China}
	
	\author{Xia Zhang}
	\email{zx1134319889@163.com}
	\affiliation{School of Artificial Intelligence, Jianghan University, Wuhan 430056, China}
	
	\author{Yukun Zhu}
	\email{s2740383@ed.ac.uk}
	\affiliation{Institute for Imaging, Data and Communications, School of Engineering, The University of Edinburgh, Edinburgh EH9 3JL, United Kingdom}
	
	\author{Ming Liu}
	\email{math\_lm@163.com}
	\affiliation{School of Artificial Intelligence, Jianghan University, Wuhan 430056, China}
	
	\begin{abstract}
		
		We study lower bounds on the product of variances of two operators, not necessarily Hermitian, on a finite-dimensional Hilbert space, when the unitary inserted between the centered operators is restricted to a prescribed family.
		Using the polar decomposition, we derive a lower bound on the maximal squared overlap in terms of its unrestricted value and the operator norm of the deviation from an optimal unitary on the range of the matrix defining the overlap.
		This bound is exact when the matrix has rank at most one.
		Optimizing over the number of leading singular vectors yields a stronger bound that can remain positive even when the estimate on the full support vanishes.
		We further compare the bounds obtained by optimizing the unitary for each state with those obtained using a single control setting for a prescribed preparation class, and examine their dependence on calibration errors.
		In a four-level example with a convex preparation class, the bound obtained with a single nominal unitary equals the minimum variance product, and the bound under calibration errors can exceed the product of the separate variance minima by an arbitrarily large factor.
		For a depolarized qutrit family, the exact minimax value under an unknown angular offset bounded by $\delta$ equals its nominal value multiplied by $\cos^2\delta$ for $0\leq\delta\leq\pi/2$.
	\end{abstract}
	
	\maketitle
	
	\section{Introduction}
	\label{sec:intro}
	
  Variance-based uncertainty relations constrain the variances of observables in a quantum state~\cite{Kennard1927,Robertson1929,Schrodinger1930}.
  These preparation uncertainty relations are distinct from measurement error-disturbance relations~\cite{Busch2014}.
  State-independent lower bounds on sums of variances have been used to quantify observable incompatibility and detect entanglement~\cite{Xiao2019,Schwonnek2017}.
  Such bounds have also been derived for angular momentum operators~\cite{Dammeier2015}.
  In contrast, the product of variances of any two observables in finite dimension has a zero minimum over all quantum states, since an eigenstate of either observable makes its variance vanish.
  The same holds for the generalized variance of non-Hermitian operators by choosing a normalized right eigenvector of either operator.
  A strictly positive uniform lower bound on the product of variances therefore requires restricting the set of admissible states.
	
  Stronger uncertainty relations in terms of sums and products of variances have been derived~\cite{MacconePati2014,XiaoJing2016,Xiao2022}.
  State-independent bounds have been obtained using Lie algebraic methods, eigenvalue minimization, and state polynomial optimization~\cite{DeGuise2018,Giorda2019,MoranHuber2024}.
  Uncertainty relations have also been established for unitary operators~\cite{MassarSpindel2008,BagchiPati2016,Bong2018,Yu2019,HuJing2022}.
  For general non-Hermitian operators, bounds on the product of variances have been derived using the Cauchy-Schwarz inequality or positivity of Gram matrices, together with proposals for measuring the relevant expectation values and overlaps~\cite{Pati2015,ZhaoZhang2022}.
  Auxiliary operators have also been used to strengthen variance bounds~\cite{Zheng2020}.
  In the uncertainty relations for unitary operators cited above, the uncertainty is associated with the unitary operators themselves.
  Here, we instead insert a unitary between two centered operators and optimize the modulus of the resulting overlap.
  When the inserted unitary is unrestricted, the maximal squared overlap equals the square of the trace norm of the matrix defined in Eq.~\eqref{eq:Mdef}~\cite{Bhatia1997,Watrous2018}.
  An optimal unitary can be obtained from the polar decomposition of this matrix.
  For two bipartite pure states, Bostanci et al.~\cite{Bostanci2026} bounded the deviation of a local unitary from the canonical Uhlmann transformation on the projected input state in terms of the difference between the achieved and optimal overlaps.
  Here we instead derive lower bounds on the squared overlap from bounds on the deviation of an available unitary from an optimal one.
  When the available unitaries are restricted to a prescribed family, the unrestricted maximum need not be attainable.
  The central question is therefore how much of this maximum can be retained under such a restriction.

  We derive a lower bound on the restricted maximum in terms of the unrestricted maximum and the operator norm of the deviation from an optimal unitary, up to a global phase.
  The norm is evaluated on the range of the polar partial isometry without projecting the output onto its initial subspace.
  This bound is exact when the matrix defining the overlap has rank at most one.
  We also give a necessary and sufficient condition for the restricted and unrestricted maxima to coincide and derive a lower bound for any fixed unitary with a prescribed error bound.
  A norm estimate on the full support, however, can give a zero lower bound even when the restricted maximum is close to the unrestricted one.
  We obtain a stronger bound by restricting the norm estimate to the subspace spanned by the left singular vectors corresponding to the largest singular values and bounding the contribution of the remaining singular values separately.

  We then consider the case where a single control setting must be chosen before the prepared state is known.
  This leads to a minimax problem over a prescribed preparation class, with bounded calibration errors included in the optimization.
  In a four-level example involving non-Hermitian operators, the optimal worst-case squared overlap decreases when the same control setting is required for both preparations and decreases further under an unknown angular offset bounded by $\delta$, with $0<\delta\leq\pi/4$.
  In contrast, for a family of depolarized qutrit states, the same nominal unitary maximizes the squared overlap for every state.
  The exact minimax value under calibration error equals its nominal value multiplied by $\cos^2\delta$ for $0\leq\delta\leq\pi/2$.
  In another four-level example with a convex preparation class, the bound obtained using a single unitary attains the minimum variance product in the absence of calibration errors and can still exceed the product of the separate variance minima when calibration errors are present.
  These control restrictions affect the lower bounds obtained from overlaps, not the variance product itself.

  The paper is organized as follows.
  Sec.~\ref{sec:overlap} develops the pointwise bounds for restricted unitary optimization.	
  Sec.~\ref{sec:robust} considers preparation classes and calibration uncertainty, including two four-level examples and a conditional interferometric readout.	Sec.~\ref{sec:qutrit} derives the exact minimax value under calibration error for the depolarized qutrit model.
  Sec.~\ref{sec:conclusion} concludes the paper, while detailed proofs and calculations are collected in Appendix~\ref{app:proofs}.
	
	\section{Bounds on variance products and unitary optimization}
	\label{sec:overlap}
	
	Let $\Hil\simeq\mathbb C^d$ be a finite-dimensional complex Hilbert space.
	The identity operator on $\Hil$ is denoted by $\id$.
	We write $\mathcal B(\Hil)$ for the algebra of linear operators on $\Hil$, $\mathcal U(\Hil)$ for the group of unitary operators on $\Hil$, and
	$\States(\Hil)
	=
	\left\{	\rho\in\mathcal B(\Hil)	\,\middle|\,
	\rho\geqslant 0,\;
	\Tr\rho=1\right\}$
	for the set of density operators.
	For $X\in\mathcal B(\Hil)$, we use the trace norm
	$\|X\|_1=\Tr\sqrt{X^\dagger X}$, the Hilbert-Schmidt norm
	$\|X\|_2=\sqrt{\Tr(X^\dagger X)}$, and the operator norm
	$\|X\|_\infty=\max_{\|\psi\|=1}\|X\psi\|$.
	The Hilbert-Schmidt inner product is
	$\langle X,Y\rangle_{\mathrm{HS}}
	=
	\Tr(X^\dagger Y)$.
	For $\rho\in\States(\Hil)$ and $X\in\mathcal B(\Hil)$, let 
	$\langle X\rangle_\rho=\Tr(\rho X)$ denote the expectation value of $X$ in the state $\rho$, and let $\widetilde X_\rho=X-\langle X\rangle_\rho\id$ denote the corresponding centered operator.
	Throughout, we use the generalized variance
	\begin{align}
		\Var_\rho(X)
		&=
		\Tr\left(	\rho\,\widetilde X_\rho^\dagger	\widetilde X_\rho\right)
		=
		\Tr(\rho X^\dagger X)
		-
		\bigl|\Tr(\rho X)\bigr|^2.
		\label{eq:generalized-variance}
	\end{align}
	It is real and nonnegative for every $X\in\mathcal B(\Hil)$ and reduces to the ordinary variance when $X$ is Hermitian.
	For nonnormal $X$, the variance in Eq.~\eqref{eq:generalized-variance} generally differs from $\Tr(\rho\widetilde X_\rho\widetilde X_\rho^\dagger)$.
	Here the adjoint and variance are defined with respect to the standard inner product, rather than a modified metric as in Refs.~\cite{Shukla2023,Song2025,Wang2025}.
	
	For $A,B\in\mathcal B(\Hil)$ and $U\in\mathcal U(\Hil)$, define the overlap with a unitary insertion by
	\begin{align}	\label{eq:C}
		C_\rho^U(A,B)
		\coloneqq
		\Tr\left(\rho\,\widetilde A_\rho^\dagger U 
		\widetilde B_\rho\right).
	\end{align}
	Equivalently,
	\begin{align}\label{eq:Cequivalent}
		C_\rho^U(A,B)
		=
		\left\langle \widetilde A_\rho\sqrt{\rho},
		U\widetilde B_\rho\sqrt{\rho}\right\rangle_{\rm HS}.
	\end{align}
	The unitary $U$ acts by left multiplication rather than conjugation.
	Since $U\widetilde B_\rho$ need not be centered, we refer to $C_\rho^U(A,B)$ as an overlap rather than a covariance.
	For a prescribed nonempty compact family $\Rot\subseteq\mathcal U(\Hil)$, define the maximal squared overlap over $\Rot$ by
	\begin{align}	\label{eq:Bdef}
		\mathcal B_{\Rot,\rho}(A,B)
		\coloneqq
		\max_{U\in\Rot}	\left|C_\rho^U(A,B)\right|^2.
	\end{align}
	
	For the optimization below, define
	\begin{align}	\label{eq:Mdef}
		M_\rho(A,B)
		&\coloneqq 	\tB\,\rho\,\tA^\dagger.
	\end{align}
	Cyclicity of the trace gives
	\begin{align}\label{eq:trace-representation}
		C_\rho^U(A,B)
		&=\Tr\left[U M_\rho(A,B)\right].
	\end{align}
	The overlap is generally complex because $\tA^\dagger U\tB$ need not be Hermitian.
	Its real and imaginary parts are nevertheless expectation values of Hermitian operators:
	\begin{align}
		\operatorname{Re}C_\rho^U(A,B)
		&=
		\frac{1}{2}
		\left\langle
		\tA^\dagger U\tB
		+
		\tB^\dagger U^\dagger\tA
		\right\rangle_\rho,\label{eq:ReC}\\
		\operatorname{Im}C_\rho^U(A,B)
		&=
		\frac{1}{2\iu}
		\left\langle
		\tA^\dagger U\tB
		-
		\tB^\dagger U^\dagger\tA
		\right\rangle_\rho.\label{eq:ImC}
	\end{align}
	Once the expectation values of $A$ and $B$ have been estimated, Eqs.~\eqref{eq:ReC} and~\eqref{eq:ImC} allow the overlap to be reconstructed from measurements of two Hermitian operators on separate subensembles, provided that these measurements are accessible.
	
	In the robust setting, the control is fixed before the state is known, although the expectation values of $A$ and $B$ may be estimated afterward.
	The interferometric reconstruction in Sec.~\ref{subsec:readout-task} requires additional experimental assumptions that are not needed for the mathematical bounds.
	
	\begin{proposition}\label{prop:fixed}
		For any $\rho\in\States(\Hil)$, $A,B\in\mathcal B(\Hil)$, and any nonempty compact
		$\Rot\subseteq\mathcal U(\Hil)$, we have
		\begin{align}\label{eq:fixed}
			\Var_\rho(A)\Var_\rho(B)
			\geqslant
			\mathcal B_{\Rot,\rho}(A,B).
		\end{align}
	\end{proposition}
	
	{Proof}.
	By Eq.~\eqref{eq:Cequivalent} and the Hilbert-Schmidt Cauchy-Schwarz inequality, for every $U\in\Rot$,
		\begin{align}
		|C_\rho^U(A,B)|^2
		&=
		\left|
		\left\langle
		\widetilde A_\rho\sqrt{\rho},
		U\widetilde B_\rho\sqrt{\rho}
		\right\rangle_{\mathrm{HS}}
		\right|^2 \\[4pt]
		&\leqslant
		\|\widetilde A_\rho\sqrt{\rho}\|_2^2
		\|U\widetilde B_\rho\sqrt{\rho}\|_2^2 \\[4pt]
		&=
		\Var_\rho(A)
		\Var_\rho(B).
	\end{align}
	Taking the maximum over $U\in\Rot$ proves Eq.~\eqref{eq:fixed}.
	The maximum is attained by continuity and compactness. $\square$
	
	For $\Rot=\{\id\}$, Prop.~\ref{prop:fixed} recovers the inequality for the product of variances of non-Hermitian operators given for pure states in Ref.~\cite{Pati2015} and for density operators in Refs.~\cite{Zheng2020,ZhaoZhang2022}.
	For any fixed unitary $U$, the inequality follows directly from the Hilbert-Schmidt Cauchy-Schwarz inequality, while optimization over the full unitary group is governed by the standard variational formula for the trace norm~\cite{Bhatia1997,Watrous2018}.
	
	\begin{proposition} 	\label{prop:full-unitary}
		For $A,B\in\mathcal B(\Hil)$ and $\rho\in\States(\Hil)$,
		\begin{align}
			\label{eq:full-unitary-value}
			\mathcal B_{\mathcal U(\Hil),\rho}(A,B)
			=
			\left\|	M_\rho(A,B)\right\|_1^2.
		\end{align}
		If 	$\Var_\rho(A)>0$ and $\Var_\rho(B)>0$, then
		\begin{align}
			\label{eq:full-unitary-saturation}
			\mathcal B_{\mathcal U(\Hil),\rho}(A,B)
			=
			\Var_\rho(A)\Var_\rho(B)
		\end{align}
		if and only if
		\begin{align}
			\label{eq:right-Gram}
			\frac{\sqrt{\rho}\,	\widetilde A_\rho^\dagger
				\widetilde A_\rho\sqrt{\rho}}{\Var_\rho(A)}
			=
			\frac{\sqrt{\rho}\,\widetilde B_\rho^\dagger\widetilde B_\rho \sqrt{\rho}
			}{\Var_\rho(B)}.
		\end{align}
		Moreover, Eq.~\eqref{eq:full-unitary-saturation} holds for every pure state $\rho$.
	\end{proposition}
	
	If either variance vanishes, Eq.~\eqref{eq:full-unitary-saturation} holds trivially.
	When both variances are positive, define the normalized
	right Gram operators
	\begin{align}
	G_A =
	\frac{
		\sqrt{\rho}\,\widetilde A_\rho^\dagger
		\widetilde A_\rho\sqrt{\rho}}{\Var_\rho(A)},
	\quad
	G_B =
	\frac{\sqrt{\rho}\,\widetilde B_\rho^\dagger
		\widetilde B_\rho\sqrt{\rho}}{\Var_\rho(B)}.
	\end{align}
	Both are density operators.
	Using the squared fidelity
	convention
	\(F(\sigma,\tau)=\|\sqrt{\sigma}\sqrt{\tau}\|_1^2\),
	we obtain
	\begin{align}\label{eq:Gram-fidelity}
		\mathcal B_{\mathcal U(\Hil),\rho}(A,B)
		=\Var_\rho(A)\Var_\rho(B)F(G_A,G_B).
	\end{align}
	Since \(F(G_A,G_B)=1\) if and only if \(G_A=G_B\),
	Eq.~\eqref{eq:Gram-fidelity} recovers the saturation condition in Eq.~\eqref{eq:right-Gram}.
	For pure states, \(G_A=G_B=\rho\), whereas for mixed
	states these operators need not coincide.
	Thus, the
	unrestricted maximum need not saturate the variance
	product for mixed states.
	
	To compare the restricted and unrestricted maxima, write $M=M_\rho(A,B)=V|M|$ for the polar decomposition, where $|M|=(M^\dagger M)^{1/2}$.
	Let \(P\) be the orthogonal projection onto
	\(\operatorname{supp}|M|=(\ker M)^\perp\),
	and set $P^\perp\coloneqq\id-P$.
	The polar partial isometry \(V\) satisfies
	\(V^\dagger V=P\) and vanishes on
	\(P^\perp\Hil\).
	For \(M=0\), we take \(P=V=0\).
	Define
	\begin{align}\label{eq:polar-distance}
		a_{\Rot}(M)
		\coloneqq
		\min_{\substack{U\in\Rot\\ \phi\in[0,2\pi]}}
		\left\|e^{-\iu\phi}UVP-P\right\|_\infty.
	\end{align}
	The rightmost projection \(P\) restricts the
	input to \(P\Hil\), while the output
	remains unprojected.
	Thus \(a_{\Rot}(M)\) measures, up to a phase, the deviation from reversing the polar partial isometry on its initial subspace, with no projection of the output.
	
	\begin{theorem}\label{thm:polar}
		Let $\rho\in\States(\Hil)$, $A,B\in\mathcal B(\Hil)$, and let $\Rot\subseteq\mathcal U(\Hil)$ be nonempty and compact.
		With $M=M_\rho(A,B)$ and $(x)_+=\max\{x,0\}$, one has
		\begin{align}\label{eq:restricted-bound}
			\left(1-\frac{a_{\Rot}(M)^2}{2}\right)_+^2\|M\|_1^2
			\leqslant\mathcal B_{\Rot,\rho}(A,B)\leqslant\|M\|_1^2.
		\end{align}
		Moreover,
		\begin{align}\label{eq:restricted-full-equality}
			\mathcal B_{\Rot,\rho}(A,B)=\|M\|_1^2
		\end{align}
		if and only if $a_{\Rot}(M)=0$.
		If $\operatorname{rank}M\leqslant1$, then $a_{\Rot}(M)^2/2\leqslant1$ and the lower bound is exact:
		\begin{align}\label{eq:rank-one-exactness}
			\mathcal B_{\Rot,\rho}(A,B)
			=\left(1-\frac{a_{\Rot}(M)^2}{2}\right)^2\|M\|_1^2.
		\end{align}
		In particular, if $\rho$ is pure and $\Var_\rho(A)\Var_\rho(B)>0$, then
		\begin{align}\label{eq:pure-state-restricted-exactness}
			\frac{\mathcal B_{\Rot,\rho}(A,B)}{\Var_\rho(A)\Var_\rho(B)}
			=\left(1-\frac{a_{\Rot}(M)^2}{2}\right)^2.
		\end{align}

			For $M\neq0$, let $s_1\geqslant\cdots\geqslant s_r>0$ be its nonzero singular values, where $r=\operatorname{rank}M$, and let $P_k$ project onto the first $k$ right singular vectors in any ordered singular value decomposition.
			Define, for $1\leqslant k\leqslant r$,
			\begin{align}
				S_k&=\sum_{j=1}^k s_j,\quad T_k=\sum_{j=k+1}^r s_j,\label{eq:singular-sums}\\
				a_k&=\min_{\substack{U\in\Rot\\ \phi\in[0,2\pi]}}
				\left\|(e^{-\iu\phi}UV-\id)P_k\right\|_\infty.\label{eq:truncated-distance}
			\end{align}
			Then
			\begin{align}\label{eq:singular-value-bound}
				\mathcal B_{\Rot,\rho}(A,B)
				\geqslant
				\max_{1\leqslant k\leqslant r}
				\left[\left(1-\frac{a_k^2}{2}\right)S_k-T_k\right]_+^2.
			\end{align}

	\end{theorem}
	
	Thm.~\ref{thm:polar} compares the maximum squared overlap over the prescribed unitary family with the unrestricted maximum $\|M\|_1^2$.
	The quantity $a_{\Rot}(M)$ measures how closely a unitary in $\Rot$, up to a global phase, reverses the polar factor on its initial subspace.
	Geometrically, when $M = s|v\rangle\langle w|$ has rank one (including all pure states for which $M \neq 0$), $a_{\Rot}(M) = \min_{U\in\Rot,\,\phi\in[0,2\pi]} \|e^{-\iu\phi}U|v\rangle - |w\rangle\|$ reduces to the minimum Euclidean distance between the unit vectors $U|v\rangle$ and $|w\rangle$ after optimizing the phase, yielding $1 - a_{\Rot}(M)^2/2 = \max_{U\in\Rot}|\langle w|U|v\rangle|$.
	While the positive part is required at general rank, the bound is exact at rank at most one, although evaluating $a_{\Rot}(M)$ may still require optimization over $\Rot$.
	Appendix~\ref{app:compressed} compares this estimate with the weaker bound obtained by also projecting the output onto $P\Hil$.
	Since $P_r=P$, $S_r=\|M\|_1$, $T_r=0$, and $a_r=a_{\Rot}(M)$, Eq.~\eqref{eq:singular-value-bound} is never weaker than Eq.~\eqref{eq:restricted-bound}.
	The estimate for a smaller $k$ can be useful when $a_k$ is small and the remaining singular values have a small sum.
	
	For a fixed unitary, a specified error bound suffices without optimizing Eq.~\eqref{eq:polar-distance}.
	
	\begin{corollary}\label{cor:selected-command}
		For fixed $\rho,A,B$, let $M=M_\rho(A,B)=V|M|$ and $P$ be as above, and let $W$ be a unitary satisfying $WVP=P$.
		If a unitary $U$, a phase $\phi\in\mathbb R$, and a number $\epsilon\geqslant0$ satisfy
		\begin{align}\label{eq:selected-command-error}
			\left\|(e^{-\iu\phi}U-W)VP\right\|_\infty\leqslant\epsilon,
		\end{align}
		then
		\begin{align}\label{eq:selected-command-bound}
			|C_\rho^U(A,B)|^2
			\geqslant\left(1-\frac{\epsilon^2}{2}\right)_+^2\|M\|_1^2.
		\end{align}
	\end{corollary}
	
	The condition follows, in particular, from the stronger assumption $\|e^{-\iu\phi}U-W\|_\infty\leqslant\epsilon$.
	The corollary uses the same operator identity as Thm.~\ref{thm:polar}; both proofs are given in Appendix~\ref{app:selected-command}.
	It applies to fixed $\rho,A,B$ and does not, without an additional uniform estimate, supply one unitary for an entire preparation class.
	A global covering estimate and its quantifier order are discussed in Appendix~\ref{app:covering}.

	For a nominal unitary $U_0$ and $M\neq0$, suppose that for each $k$ an error bound $\epsilon_k\geqslant0$ and a phase $\phi_k$ satisfy
	\begin{align}\label{eq:truncated-fixed-error}
		\|(e^{-\iu\phi_k}U_0 V-\id)P_k\|_\infty\leqslant\epsilon_k.
	\end{align}
	If the implemented unitary $\widehat U$ satisfies $\|\widehat U-U_0\|_\infty\leqslant\gamma$, the triangle inequality gives a corresponding error bound $\epsilon_k+\gamma$ on $P_k\Hil$.
	The proof of Eq.~\eqref{eq:singular-value-bound} then gives
	\begin{align}\label{eq:truncated-calibration-bound}
		|C_\rho^{\widehat U}(A,B)|^2\geqslant
		\max_{1\leqslant k\leqslant r}
		\left[\left(1-\frac{(\epsilon_k+\gamma)^2}{2}\right)S_k-T_k\right]_+^2.
	\end{align}
	Here $U_0$ is the same for all $k$; the phases are used only to estimate the modulus of the overlap.
	If these assumptions hold throughout a preparation class for the same nominal setting and a uniform calibration error bound $\gamma$, taking the infimum of the right side over that class gives a lower bound on $L_{\rm cal}$ defined in Sec.~\ref{sec:robust}, with zero assigned when $M=0$.

	\subsection{An example with a mixed state and a matrix of rank two}
	\label{subsec:rank-two}
	
	To illustrate an estimate obtained from specified control parameters, take $\rho=\id/2$ on $\mathbb C^2$ and
	\begin{align}\label{eq:rank-two-operators}
		A=\begin{pmatrix}0&1\\1&0\end{pmatrix},\quad
		B=\begin{pmatrix}0&e^{\iu\alpha}\\\tfrac12e^{-\iu\alpha}&0\end{pmatrix}.
	\end{align}
	The operator $B$ is non-Hermitian and nonnormal.
	Let $\sigma_z=\operatorname{diag}(1,-1)$ and restrict the nominal control to $U_\theta=e^{-\iu\theta\sigma_z}$ with $|\theta|\leqslant\beta$.
	Assume $0\leqslant\beta<\alpha$, $\alpha+\beta\leqslant\pi/2$, and $h=\alpha-\beta<\pi/2$, and denote this family by $\Rot_\beta$.
	Both means vanish, the variance product is $5/8$, and
	\begin{align}\label{eq:rank-two-M}
		M=\frac12\operatorname{diag}(e^{\iu\alpha},\tfrac12e^{-\iu\alpha}),\quad
		\|M\|_1^2=\frac9{16}.
	\end{align}
	Here $\operatorname{rank}M=2$, $P=\id$, and $V=e^{\iu\alpha\sigma_z}$.
	Direct calculation gives
	\begin{align}\label{eq:rank-two-comparison}
		a_{\Rot_\beta}(M)&=2\sin(h/2),\\
		\mathcal B_{\Rot_\beta,\rho}(A,B)&=\frac{5+4\cos(2h)}{16}.
	\end{align}
	The maximum is attained at $\theta=\beta$, corresponding to the nominal unitary $U_\beta=e^{-\iu\beta\sigma_z}$.
	The unitary $W=e^{-\iu\alpha\sigma_z}$ satisfies $WVP=P$, and the angle difference gives $\|U_\beta-W\|_\infty=2\sin(h/2)$.
	Equation~\eqref{eq:restricted-bound} and Cor.~\ref{cor:selected-command} both give $|C_{\rho}^{U_{\beta}}(A,B)|^{2}\geqslant 9\cos^{2}h/16$, which is below the exact value by $\sin^{2}h/16$.
	For $k=1$, the phase can be chosen to align the leading singular vector exactly, so $a_1=0$, $S_1=1/2$, and $T_1=1/4$.
	Equation~\eqref{eq:singular-value-bound} therefore gives
	\begin{align}\label{eq:rank-two-truncation}
		\mathcal B_{\Rot_\beta,\rho}(A,B)\geqslant\max\left\{\frac9{16}\cos^2h,\frac1{16}\right\}.
	\end{align}
	This bound strictly improves Eq.~\eqref{eq:restricted-bound} for $h>\arccos(1/3)$.
	Figure~\ref{fig:rank2} compares these bounds with the compressed estimate discussed in Appendix~\ref{app:rank-two}.
	
	\begin{figure*}[t]
		\centering
		\includegraphics[width=0.78\textwidth]{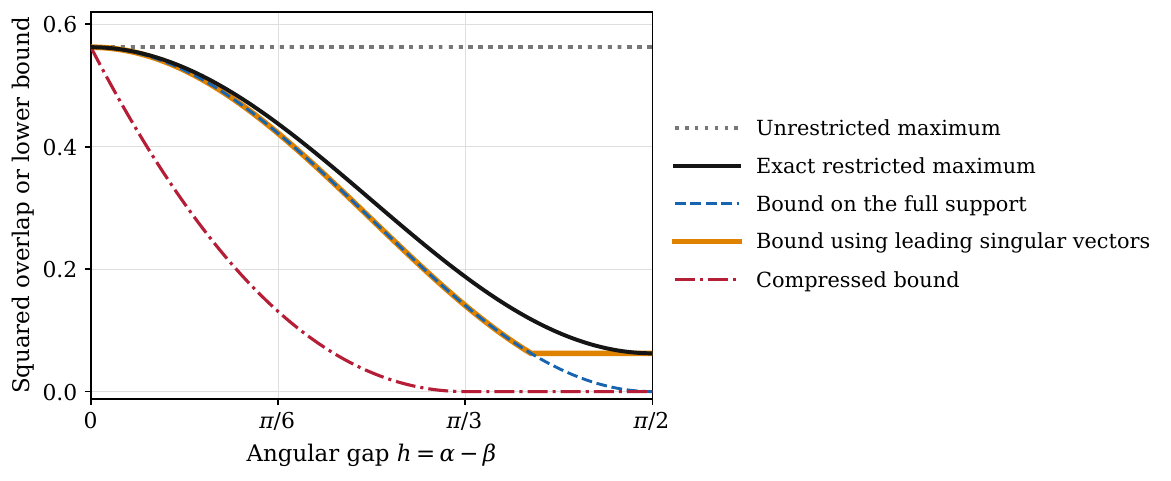}
		\caption{(color online) Exact restricted maximum $[5+4\cos(2h)]/16$ (black solid), the bound in Eq.~\eqref{eq:restricted-bound} (blue dashed), the bound in Eq.~\eqref{eq:rank-two-truncation} (orange solid), and the compressed bound in Eqs.~\eqref{eq:compressed-comparison} and~\eqref{eq:compressed-bound} (red dash-dotted), as functions of $h=\alpha-\beta$.
		The gray dotted line marks the unrestricted maximum $9/16$.
		The orange curve coincides with the blue curve up to $h=\arccos(1/3)$ and remains at $1/16$ thereafter.
		The endpoint values are shown by continuity.}
		\label{fig:rank2}
	\end{figure*}
	
	To include a bounded perturbation of the generator, replace $U_\beta$ by $\widehat U_\beta=e^{-\iu(\beta\sigma_z+K)}$, where $K=K^\dagger$, $\gamma\geqslant0$, and $\|K\|_\infty\leqslant\gamma$.
	The generators are dimensionless, with the evolution time absorbed into their definition; no commutation with $\sigma_z$ is assumed.
	Duhamel's formula gives $\|\widehat U_\beta-U_\beta\|_\infty\leqslant\gamma$.
	Thus, for every such $K$,
	\begin{align}\label{eq:rank-two-generator-bound}
		|C_\rho^{\widehat U_\beta}(A,B)|^2
		\geqslant\frac9{16}
		\left(1-\frac{[2\sin(h/2)+\gamma]^2}{2}\right)_+^2.
	\end{align}
	For the same nominal unitary $U_\beta$, the first right singular vector is $|0\rangle$, with $U_\beta V|0\rangle=e^{\iu h}|0\rangle$.
	Thus $\epsilon_1=0$ in Eq.~\eqref{eq:truncated-fixed-error} by taking $\phi_1=h$.
	Substituting $S_1=1/2$ and $T_1=1/4$ into Eq.~\eqref{eq:truncated-calibration-bound} gives
	\begin{align}\label{eq:rank-two-generator-truncation}
		|C_\rho^{\widehat U_\beta}(A,B)|^2
		\geqslant\frac1{16}(1-\gamma^2)_+^2.
	\end{align}
	Taking the larger of the bounds in Eqs.~\eqref{eq:rank-two-generator-bound} and \eqref{eq:rank-two-generator-truncation} gives a positive lower bound for $\gamma<1$, even when the former bound vanishes.
	For comparison, the trace norm inequality gives
	\begin{align}\label{eq:rank-two-direct-bound}
		|C_\rho^{\widehat U_\beta}(A,B)|^2
		\geqslant\left(|C_\rho^{U_\beta}(A,B)|-\gamma\|M\|_1\right)_+^2.
	\end{align}
	For $h=1.4$ and $\gamma=0.2$, the bounds in Eqs.~\eqref{eq:rank-two-generator-bound}, \eqref{eq:rank-two-direct-bound}, and \eqref{eq:rank-two-generator-truncation} are $0$, approximately $0.0162$, and $0.0576$, respectively.
	These are lower bounds valid for every allowed $K$; they do not establish that $\beta$ remains optimal under perturbations.
	Appendix~\ref{app:rank-two} verifies the calculations and also gives an example in which a small nonzero singular value makes the norm estimates on the full support uninformative.
	For that example, Eq.~\eqref{eq:singular-value-bound} recovers the exact restricted maximum using the deviation on the first right singular vector and the remaining singular value.
	The next section considers the additional requirement that one unitary be chosen before the prepared state is known.
	
	
	\section{Optimization over preparation classes and robust bounds}
	\label{sec:robust}
	
	The pointwise optimization in Sec.~\ref{sec:overlap} allows the unitary to depend on the state.
	If the unitary must be chosen before the state is known, the relevant quantity is its minimum squared overlap over the preparation class.
	We compare these two orders of optimization and then include bounded calibration errors.
	
	\subsection{Preparation classes and order of optimization}
	\label{subsec:information-order}
	
	Over all density operators, a normalized right eigenvector of $A$ yields a pure state with $\Var_\rho(A)=0$, even when $A$ is non-Hermitian.
	Prop.~\ref{prop:fixed} then forces the optimized overlap to vanish for that state.
	A positive uniform lower bound therefore requires a restricted preparation class.
	Let $\mathcal S\subseteq\States(\Hil)$ be a nonempty compact preparation class, and set
	\begin{align}
		\label{eq:GammaS}
		\Gamma_{\mathcal S}(A,B)
		\coloneqq
		\min_{\rho\in\mathcal S}
		\Var_\rho(A)\Var_\rho(B).
	\end{align}
	The dependence on the fixed pair $A,B$ is suppressed in the notation $L_{\rm ad}$, $L_{\rm rob}$, and $L_{\rm cal}$ below.
	We distinguish the following two orders of state and control optimization:
	\begin{align}	\label{eq:Lad}
		L_{\rm ad}(\mathcal S,\Rot)
		&\coloneqq
		\min_{\rho\in\mathcal S}
		\max_{U\in\Rot}
		\left|C_\rho^U(A,B)\right|^2,\\	\label{eq:Lrob}
		L_{\rm rob}(\mathcal S,\Rot)
		&\coloneqq
		\max_{U\in\Rot}
		\min_{\rho\in\mathcal S}
		\left|C_\rho^U(A,B)\right|^2.
	\end{align}
	The adaptive value $L_{\rm ad}$ allows a different unitary to be selected for each state.
	The robust value $L_{\rm rob}$ requires one unitary to be used for every state in $\mathcal S$.
	
	To include a bounded systematic offset, let $\mathcal K$ and $\mathcal E$ be nonempty compact parameter sets.
	Here $g\in\mathcal K$ is the chosen control setting and $e\in\mathcal E$ is the unknown offset.
	The implemented unitary is described by a continuous map
	\begin{align}
		U:\mathcal K\times\mathcal E\longrightarrow\mathcal U(\Hil).
	\end{align}
	The offset is treated in the worst case rather than as a random variable; a
	stochastic error model would require an average or a specified risk functional.
	Define the robust value with calibration error by
	\begin{align}
		\label{eq:Lcal}
		L_{\rm cal}(\mathcal S,\mathcal K,\mathcal E)
		\coloneqq
		\max_{g\in\mathcal K}
		\min_{\substack{\rho\in\mathcal S\\ e\in\mathcal E}}
		\left|C_\rho^{U(g,e)}(A,B)\right|^2.
	\end{align}
	The dependence of $L_{\rm cal}$ on the implementation map $U$ is also suppressed.
	
	\begin{theorem} \label{thm:hierarchy}
		Let $A,B\in\mathcal B(\Hil)$, let $\mathcal S\subseteq\States(\Hil)$ be nonempty and compact, and let $\mathcal K$ and $\mathcal E$ be nonempty compact sets.
		Suppose that
		$U:\mathcal K\times\mathcal E\to\mathcal U(\Hil)$ is continuous.
		For a fixed nominal offset $e_0\in\mathcal E$, define
		\begin{align}
			\Rot_0
			\coloneqq
			\{U(g,e_0):g\in\mathcal K\}.
		\end{align}
		Then
		\begin{align}
			\label{eq:hierarchy}
			\Gamma_{\mathcal S}(A,B)
			\geqslant
			L_{\rm ad}(\mathcal S,\Rot_0)
			\geqslant
			L_{\rm rob}(\mathcal S,\Rot_0)
			\geqslant
			L_{\rm cal}(\mathcal S,\mathcal K,\mathcal E).
		\end{align}
	\end{theorem}
	
	The three inequalities in Eq.~\eqref{eq:hierarchy} follow, respectively, from Prop.~\ref{prop:fixed}, the weak minimax inequality, and the inclusion of the nominal offset $e_0$ in $\mathcal E$.
	Neither convexity nor a minimax equality is required.
	Table~\ref{tab:orders} summarizes the information available when the control is selected.
\begin{table}[tbp]
	\caption{Optimization order and information available when the control is selected.}
	\label{tab:orders}
	\centering
	\begin{tabular*}{\columnwidth}{@{\extracolsep{\fill}}lll@{}}
		\toprule
		Quantity & Order & Information at selection \\
		\midrule
		$L_{\rm ad}$ & $\min_\rho\max_U$ & $\rho$ known \\
		$L_{\rm rob}$ & $\max_U\min_\rho$ & $\rho$ unknown \\
		$L_{\rm cal}$ & $\max_g\min_{\rho,e}$ & $\rho,e$ unknown \\
		\bottomrule
	\end{tabular*}
\end{table}

\subsection{A conditional readout task}
	\label{subsec:readout-task}
	
	Interferometry has been used to measure expectation values of non-Hermitian operators~\cite{Nirala2019}.
	Quantum circuits have also been proposed for generalized expectation values between two states~\cite{Huang2023}, and uncertainty relations for non-Hermitian operators have been tested optically~\cite{Zhao2024}.
	In our setting, a single deterministic control setting $g$ is chosen before the prepared state $\rho \in \mathcal{S}$ is known, and the implemented unitary $U(g,e)$ carries a fixed, unknown offset $e$.
	Using fixed unitary decompositions $A=\sum_{j}a_{j}V_{j}$ and $B=\sum_{k}b_{k}W_{k}$ with known coefficients $a_{j}, b_{k}$ and reference unitaries $V_{j}, W_{k}$, ancillary interferometry estimates $\Tr[\rho V_{j}^{\dagger}U(g,e)W_{k}]$ without identifying $e$~\cite{Ekert2002}.
	The construction in Appendix~\ref{app:readout} uses at most 13 circuits with controlled gates, independently of the system dimension.
	Nine circuits estimate the traces involving the inserted unitary, and four estimate the expectation values of $A$ and $B$.
	Each circuit is followed by measurements of the ancillary Pauli $X$ and $Y$ operators on separate copies.
	The circuits do not depend on $\rho$ or $e$, and the expectation values of $A$ and $B$ are subtracted in classical postprocessing.
	
	This readout interpretation relies on explicit access assumptions: independent copies of the same unknown state $\rho \in \mathcal{S}$, coherent controlled access to the implemented gate $U(g,e)$ with $e$ fixed across runs, and ideal ancillary preparation, controlled reference operations, phase reference, and readout.
	Here the prescribed family restricts the designated insertion $U(g,e)$ rather than all gates synthesizable from the auxiliary operations, and the preparation class and error budget are prior assumptions rather than conclusions of the readout.
	Controlled access is a stronger requirement than ordinary black-box access to an unknown unitary~\cite{Araujo2014}, and finite-sample certification requires propagating statistical uncertainties across all estimated traces and means.
	Without these access assumptions, the optimization quantities in Sec.~\ref{subsec:information-order} retain their mathematical meaning, while this interferometric interpretation is not asserted.

	\subsection{A four-level example with strict minimax inequalities}
	\label{subsec:strict-hierarchy}
	
	Both inequalities between the three overlap bounds in Thm.~\ref{thm:hierarchy} can be strict.
	Consider $\Hil\simeq\mathbb C^4$ with ordered orthonormal basis
	$\{|1\rangle,|2\rangle,|3\rangle,|4\rangle\}$ and
	\begin{align}
		\label{eq:strict-example-AB}
		A&=|3\rangle\langle1|+|3\rangle\langle2|,\\
		B&=|3\rangle\langle1|+|4\rangle\langle2|.
	\end{align}
	Both operators are nonzero, satisfy $A^2=B^2=0$, and are therefore non-Hermitian.
	Let $\mathcal S_2=\{\rho_1,\rho_2\}$, where $\rho_j=|j\rangle\langle j|$ for $j=1,2$.
	This class contains the two possible preparations and does not include their mixtures.
	Consider the unitary operator $U_\theta$ defined by
	\begin{align}
		\label{eq:strict-example-U}
		U_\theta =& |1\rangle\langle1| + |2\rangle\langle2| + \cos\theta\bigl(|3\rangle\langle3|+|4\rangle\langle4|\bigr) \\
		&+ \sin\theta\bigl(|3\rangle\langle4|-|4\rangle\langle3|\bigr),
	\end{align}
	where $\theta\in\mathbb R$.
	Write
	$\Rot_4=\{U_\theta:\theta\in[0,2\pi]\}$
	for this nominal unitary family.
	For both states, the expectation values of $A$ and $B$ vanish and
	$\Var_{\rho_j}(A)=\Var_{\rho_j}(B)=1$.
	Direct evaluation gives
	\begin{align}
		\label{eq:strict-example-overlaps}
		\left|C_{\rho_1}^{U_\theta}(A,B)\right|^2
		&=\cos^2\theta,
		&
		\left|C_{\rho_2}^{U_\theta}(A,B)\right|^2
		&=\sin^2\theta.
	\end{align}
	The adaptive and robust values are
	\begin{align}
		L_{\rm ad}(\mathcal S_2,\Rot_4)
		&=1,\\
		L_{\rm rob}(\mathcal S_2,\Rot_4)
		&=\max_\theta\min\{\cos^2\theta,\sin^2\theta\}
		=\frac12,
	\end{align}
	where the robust optimum is attained at $\theta=\pi/4\pmod{\pi/2}$.
	
	For the calibration model, take $\mathcal K_4=[0,2\pi]$,
	$\mathcal E_\delta=[-\delta,\delta]$ with $0\leqslant\delta\leqslant\pi/4$, and let the control setting $\theta$ implement $U(\theta,e)=U_{\theta+e}$.
	Writing $h(x)=\min\{\cos^2x,\sin^2x\}$, one obtains
	\begin{align}
		L_{\rm cal}(\mathcal S_2,\mathcal K_4,\mathcal E_\delta)
		&=\max_\theta\min_{|e|\leqslant\delta}h(\theta+e)
		=\sin^2\left(\frac{\pi}{4}-\delta\right).
	\end{align}
	For $0\leqslant\delta<\pi/4$, an optimal setting is $\theta=\pi/4\pmod{\pi/2}$.
	At $\delta=\pi/4$, every setting has worst-case value zero.
	Consequently, for $0<\delta\leqslant\pi/4$,
	\begin{align}
		\label{eq:strict-hierarchy-example}
		L_{\rm ad}(\mathcal S_2,\Rot_4)
		>L_{\rm rob}(\mathcal S_2,\Rot_4)
		>L_{\rm cal}(\mathcal S_2,\mathcal K_4,\mathcal E_\delta).
	\end{align}
	The first reduction arises because the two preparations have no common maximizing angle; the second results from minimization over the allowed offsets.
	The detailed calculation is given in Appendix~\ref{app:strict-example}.
	The preparation domain matters: if $\mathcal S_2$ is replaced by its convex hull, both $L_{\rm ad}$ and $L_{\rm rob}$ equal $1/2$, as shown in the same appendix.
	The restriction to a deterministic control setting also matters: an equal mixture of settings $0$ and $\pi/2$ gives an average squared overlap $1/2$ for either preparation if the same offset $e$ applies to both settings.
	This is a different objective from $L_{\rm cal}$ and is not covered by Eq.~\eqref{eq:strict-hierarchy-example}.
	
	
	\subsection{Positive bounds for preparation classes}
	\label{subsec:positive-class}
	
	We now distinguish positivity of the overlap bounds from positivity of the variance product minimum itself.
	The minimum eigenvalue estimate below provides an independent bound for the qutrit example.
	For $X\in\mathcal B(\Hil)$, define
	\begin{align}
		Z(X)
		\coloneqq
		\left\{
		\rho\in\States(\Hil):
		\Var_\rho(X)=0
		\right\}.
	\end{align}
	For a nonempty compact set $\mathcal S\subseteq\States(\Hil)$, let
	\begin{align}
		v_{\mathcal S}(X)
		\coloneqq
		\min_{\rho\in\mathcal S}
		\Var_\rho(X).
	\end{align}
	
	\begin{proposition}	\label{prop:preparation-class-positivity}
		Let $A,B\in\mathcal B(\Hil)$ and let $\mathcal S\subseteq\States(\Hil)$ be nonempty and compact.
		Then $\Gamma_{\mathcal S}(A,B)>0$ if and only if
		\begin{align}\label{eq:preparation-class-positivity}
			\mathcal S\cap
			\bigl[Z(A)\cup Z(B)\bigr]
			=
			\varnothing.
		\end{align}
		Moreover,
		\begin{align}\label{eq:gap-product}
			\Gamma_{\mathcal S}(A,B)
			\geqslant
			v_{\mathcal S}(A)v_{\mathcal S}(B).
		\end{align}
	\end{proposition}
	
	Prop.~\ref{prop:preparation-class-positivity} characterizes positivity of the variance product minimum, which need not imply a positive lower bound from the overlap.
	A uniform lower bound on the smallest eigenvalue of the admissible states gives the following explicit estimate.
	
	For $0<\varepsilon\leqslant1$, set
	\begin{align}
		\mathcal S_\varepsilon
		&\coloneqq
		\left\{
		\rho\in\States(\Hil):
		\lambda_{\min}(\rho)\geqslant\frac{\varepsilon}{d}
		\right\}\\
		&=
		\left\{
		\rho\in\States(\Hil):
		\rho\geqslant\frac{\varepsilon}{d}\id
		\right\}.
	\end{align}
	Define the Hilbert-Schmidt distance from $X$ to the scalar operators by
	\begin{align}\label{eq:HS-distance}
		\operatorname{d}_{\rm HS}
		\left(X,\mathbb C\id\right)^2
		\coloneqq
		\min_{z\in\mathbb C}
		\|X-z\id\|_2^2
		=
		\|X\|_2^2
		-
		\frac{|\Tr X|^2}{d}.
	\end{align}
	
	\begin{corollary}\label{cor:minimum-eigenvalue-bound}
		For $A,B\in\mathcal B(\Hil)$ and $0<\varepsilon\leqslant1$, one has
		\begin{align}
			\label{eq:minimum-eigenvalue-bound}
			\Gamma_{\mathcal S_\varepsilon}(A,B)
			\geqslant
			\frac{\varepsilon^2}{d^2}
			\operatorname{d}_{\rm HS}
			\left(A,\mathbb C\id\right)^2
			\operatorname{d}_{\rm HS}
			\left(B,\mathbb C\id\right)^2.
		\end{align}
	\end{corollary}
	
	For Hermitian $A, B$, let $[A,B]=AB-BA$ and define the minimum magnitude of the commutator expectation over $\mathcal S$ by
	\begin{align}\label{eq:kappa}
		\kappa_{\mathcal S}(A,B)
		=
		\min_{\rho\in\mathcal S}
		\left|\Tr\left(\rho\,(-\iu[A,B])\right)\right|.
	\end{align}
	Robertson's relation, minimized over $\mathcal S$ and combined with Eq.~\eqref{eq:gap-product} and Thm.~\ref{thm:hierarchy}, gives
	\begin{align}\label{eq:combined}
		\Gamma_{\mathcal S}(A,B)
		\geqslant
		\max\left\{ v_{\mathcal S}(A)v_{\mathcal S}(B),
		\frac{\kappa_{\mathcal S}(A,B)^2}{4}, L_{\rm ad}(\mathcal S,\Rot)
		\right\}.
	\end{align}
	For non-Hermitian operators, the first and third terms remain valid, while the Hermitian commutator term is omitted.
	When one unitary must be selected for the class, $L_{\rm ad}$ can be replaced by $L_{\rm rob}$, or by $L_{\rm cal}$ if calibration offsets are included.
	If $\id\in\Rot$ and $A, B$ are Hermitian, both $L_{\rm ad}$ and $L_{\rm rob}$ already dominate the commutator term, as follows from the imaginary part of $C_\rho^{\id}(A,B)$.
	
	In both the four-level example with two preparations and the qutrit interval below, the two variances attain their minima simultaneously, so $v_{\mathcal S}(A)v_{\mathcal S}(B)=\Gamma_{\mathcal S}(A,B)$.
	These examples therefore serve to isolate and compare overlap bounds under different control assumptions.

	When the two variances are minimized at different states, the product of their separate minima can instead be much smaller than $\Gamma_{\mathcal S}(A,B)$.
	To illustrate the advantage of the overlap bound in this case, take, on $\mathbb C^4$,
	\begin{align}\label{eq:advantage-AB}
	A&=\lambda|3\rangle\langle1|+|3\rangle\langle2|,\\
	B&=|4\rangle\langle1|+\lambda|4\rangle\langle2|,
	\end{align}
	where $0<\lambda<1$.
	Consider the convex preparation class $\mathcal S_{\rm seg}=\{\rho_t:0\leqslant t\leqslant1\}$, with $\rho_t=t|1\rangle\langle1|+(1-t)|2\rangle\langle2|$.
	Both means vanish, and
	\begin{align}\label{eq:advantage-variances}
		\Var_{\rho_t}(A)&=t\lambda^2+1-t,\\
		\Var_{\rho_t}(B)&=t+(1-t)\lambda^2.
	\end{align}
	Their product is $\lambda^2+t(1-t)(1-\lambda^2)^2$, whereas the two variances attain their minima at opposite endpoints of the interval.
	Hence
	\begin{align}\label{eq:advantage-product}
		\Gamma_{\mathcal S_{\rm seg}}(A,B)&=\lambda^2,\\
		v_{\mathcal S_{\rm seg}}(A)v_{\mathcal S_{\rm seg}}(B)&=\lambda^4.
	\end{align}
	Since $M_{\rho_t}(A,B)=\lambda|4\rangle\langle3|$ for every $t$, the rotation $U_\theta$ in Eq.~\eqref{eq:strict-example-U} gives
	\begin{align}\label{eq:advantage-overlap}
		|C_{\rho_t}^{U_\theta}(A,B)|^2=\lambda^2\sin^2\theta.
	\end{align}
	In particular, the bound for $U=\id$ vanishes on the entire class, whereas the single setting $\theta=\pi/2$ attains the maximum over all unitaries for every $t$.
	Thus
	\begin{align}\label{eq:advantage-adrob}
		L_{\rm ad}(\mathcal S_{\rm seg},\Rot_4)
		&=L_{\rm rob}(\mathcal S_{\rm seg},\Rot_4)\\
		&=\Gamma_{\mathcal S_{\rm seg}}(A,B)=\lambda^2.
	\end{align}
	With $U(\theta,e)=U_{\theta+e}$ and $|e|\leqslant\delta$, Eq.~\eqref{eq:angular-minimax-general} with $T=\pi$ gives, for $0\leqslant\delta\leqslant\pi/2$,
	\begin{align}\label{eq:advantage-calibration}
		L_{\rm cal}(\mathcal S_{\rm seg},\mathcal K_4,\mathcal E_\delta)
		=\lambda^2\cos^2\delta.
	\end{align}
	The fixed setting $\theta=\pi/2$ attains this value without knowledge of $t$ or $e$.
	For this setting, the result for rank one in Thm.~\ref{thm:polar} is exact for every allowed $t,e$.
	The lower bound under calibration error therefore exceeds the product of the separate variance minima whenever $\lambda<\cos\delta$.
	For any fixed $\delta<\pi/2$, their ratio $\cos^2\delta/\lambda^2$ diverges as $\lambda\to0^+$, although both bounds tend to zero.

	
	\section{Depolarized qutrit with calibration error}
	\label{sec:qutrit}
	
	\begin{figure*}[t]
		\centering
		\includegraphics[width=.78\textwidth]{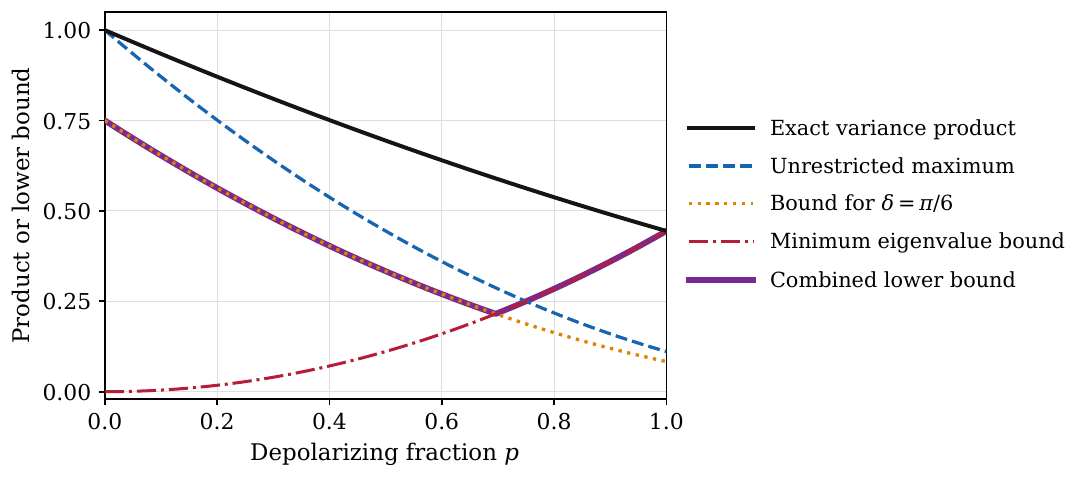}
		\caption{(color online)
			Exact variance product and lower bounds for the qutrit state
			$\rho_p=(1-p)|1\rangle\langle1|+(p/3)\id$, with $0\leqslant p\leqslant1$.
			The black solid curve is the exact variance product
			$\Var_{\rho_p}(A)\Var_{\rho_p}(B)=(1-p/3)^2$.
			The blue dashed curve is the benchmark for the full unitary group
			$\mathcal B_{\mathcal U(\Hil),\rho_p}(A,B)=(1-2p/3)^2$,
			attained by $R_{23}(\pi/2)$.
			The orange dotted curve is the pointwise bound robust to calibration error for the singleton preparation class $\{\rho_p\}$ under an unknown angular offset $|e|\leqslant\pi/6$, namely $\frac34(1-2p/3)^2$.
			The red dash-dotted curve is the minimum eigenvalue bound $4p^2/9$.
			The purple solid curve is their combined lower bound,
			$\max\{\frac34(1-2p/3)^2,\,4p^2/9\}$.
			It coincides with the orange curve below their crossing and with the red curve above it.		}
		\label{fig:qutrit}
	\end{figure*}
	
	Unlike the example with two preparations in Sec.~\ref{subsec:strict-hierarchy}, the depolarized qutrit family below admits one unitary that maximizes the squared overlap for every state.
	It therefore isolates the effect of an unknown angular offset and gives an exact minimax value under calibration error.
	In the ordered orthonormal basis $(|1\rangle,|2\rangle,|3\rangle)$, take
	\begin{align}\label{eq:qutrit-AB}
		A=\begin{pmatrix}0&-\iu&0\\ \iu&0&0\\0&0&0\end{pmatrix},
		\quad
		B=\begin{pmatrix}0&0&1\\0&0&0\\1&0&0\end{pmatrix},
	\end{align}
	and the depolarized family
	\begin{align}\label{eq:rhop}
		\rho_p=(1-p)|1\rangle\langle1|+\frac p3\id,\quad 0\leqslant p\leqslant1.
	\end{align}
	Both means vanish, so the operators are already centered.
	The overlap with $U=\id$ is zero for every $p$.
	For Hermitian $A,B$, the Robertson-Schr\"odinger lower bound is $|C_{\rho_p}^{\id}(A,B)|^2$, so both its symmetrized covariance contribution and its commutator contribution vanish.
	Let a control mix levels 2 and 3,
	\begin{align}\label{eq:R23}
		R_{23}(\theta)
		=
		\begin{pmatrix}1&0&0\\0&\cos\theta&\sin\theta\\
			0&-\sin\theta&\cos\theta\end{pmatrix}.
	\end{align}
	Write
	$\Rot_{23}=\{R_{23}(\theta):\theta\in[0,2\pi]\}$.
	Direct multiplication gives the three relevant quantities,
	\begin{align}
		\Var_{\rho_p}(A)\Var_{\rho_p}(B)
		&=(1-p/3)^2,\label{eq:q-exact}\\
		|C_{\rho_p}^{\id}(A,B)|^2
		&=0,\label{eq:q-zero}\\
		|C_{\rho_p}^{R_{23}(\theta)}(A,B)|^2
		&=(1-2p/3)^2\sin^2\theta.\label{eq:q-overlap}
	\end{align}
	The matrix is
	$M_{\rho_p}(A,B)=-\iu(1-2p/3)|3\rangle\langle2|$.
	Hence Prop.~\ref{prop:full-unitary} gives
	\begin{align}
		\mathcal B_{\mathcal U(\Hil),\rho_p}(A,B)
		=(1-2p/3)^2,
	\end{align}
	and this value is attained by $R_{23}(\pi/2)$.
	At $p=0$, the value for the full unitary group saturates the variance product.
	For $p>0$, since $\rho_p\geqslant\frac{p}{3}\id$  and
	\begin{align}
		\operatorname{d}_{\rm HS}
		\left(A,\mathbb C\id\right)^2
		=
		\operatorname{d}_{\rm HS}
		\left(B,\mathbb C\id\right)^2
		=2,
	\end{align}
	Cor.~\ref{cor:minimum-eigenvalue-bound}, applied with
	$d=3$ and $\varepsilon=p$, gives
	\begin{align}
		\Var_{\rho_p}(A)\Var_{\rho_p}(B)
		\geqslant
		\frac{4p^2}{9}.
	\end{align}
	This minimum eigenvalue bound is attained at $p=1$.
	
	Figure~\ref{fig:qutrit} compares these bounds with the robust value under calibration error derived below; the curve intersections are calculated in Appendix~\ref{app:qutrit-details}.
	
	For $0\leqslant p_0\leqslant p_1\leqslant1$, define
	$\mathcal S_{[p_0,p_1]}=\{\rho_p:p_0\leqslant p\leqslant p_1\}$.
	The same control setting $\theta=\pi/2$ is optimal for every state in the class, and therefore
	\begin{align}\label{eq:q-adrob}
		L_{\rm ad}(\mathcal S_{[p_0,p_1]},\Rot_{23})
		=L_{\rm rob}(\mathcal S_{[p_0,p_1]},\Rot_{23})
		=(1-2p_1/3)^2.
	\end{align}
	Now take $\mathcal K_{23}=[0,2\pi]$ and $\mathcal E_\delta=[-\delta,\delta]$, where
	$0\leqslant\delta\leqslant\pi/2$, and let the control setting $\theta\in\mathcal K_{23}$ implement
	\begin{align}
		U(\theta,e)=R_{23}(\theta+e),
		\quad e\in\mathcal E_\delta.
	\end{align}
	For every fixed $\theta$ and $e$, the squared overlap is minimized over the preparation class at $p=p_1$.
	Hence
	\begin{align}
		L_{\rm cal}(\mathcal S_{[p_0,p_1]},\mathcal K_{23},\mathcal E_\delta)
		&=
		\left(1-\frac{2p_1}{3}\right)^2
		\max_{\theta}
		\min_{|e|\leqslant\delta}
		\sin^2(\theta+e)\nonumber\\
		&=
		\left(1-\frac{2p_1}{3}\right)^2
		\cos^2\delta.
		\label{eq:qutrit-calibration-value}
	\end{align}
	For $0\leqslant\delta<\pi/2$, the optimal settings are $\theta=\pi/2\pmod{\pi}$.
	At $\delta=\pi/2$, every setting has worst-case value zero and is therefore optimal.
	
	Since $M_{\rho_p}(A,B)$ has rank one, the pointwise bound in Thm.~\ref{thm:polar} is exact at $\theta=\pi/2$ for every allowed $p,e$.
	Appendix~\ref{app:qutrit-details} gives the angular minimization and evaluates the norm in Eq.~\eqref{eq:polar-distance} for each implemented unitary.

	\section{Conclusion}
	\label{sec:conclusion}
	
	Using the polar decomposition, we have derived a lower bound on the maximal squared overlap over a prescribed unitary family.
	This bound is exact for matrices $M$ of rank at most one and also provides an estimate for a fixed unitary with a prescribed error bound.
	By restricting the norm estimate to the leading singular vectors, we obtain a stronger bound that can remain positive even when the estimate on the full support vanishes.
	For a four-level system with two possible preparations, requiring a single control setting strictly reduces the optimal worst-case squared overlap, and an unknown angular offset $|e|\leqslant\delta$ reduces it further for $0<\delta\leqslant\pi/4$.
	For the depolarized qutrit family, the same nominal control setting is optimal for every state, and the exact minimax value under calibration error equals its nominal value multiplied by $\cos^2\delta$ for $0\leqslant\delta\leqslant\pi/2$.
	
	In another four-level example with a convex preparation class, the bound obtained using a single control setting attains the minimum of the variance product in the absence of calibration errors.
	For any fixed $0\leqslant\delta<\pi/2$, the ratio of the bound under calibration error to the product of the separate variance minima can be arbitrarily large, although both bounds tend to zero in this limit.
	The control restrictions affect the lower bounds obtained from overlaps, not the variance product itself.
	The norm estimates require bounds on the deviation from an optimal unitary on the relevant singular subspaces and need not be tight for matrices of rank greater than one.
	The interferometric scheme assumes coherent access to controlled unitaries and ideal auxiliary operations.
	Its experimental implementation and measurement cost remain to be investigated.
	Finite-sample certification and extensions to time-dependent or stochastic errors require further analysis.
	
	\begin{acknowledgments}
		This work was supported by the Research Fund of Jianghan University (No. 2023JCYJ08).
		
	\end{acknowledgments}

	\section*{AI Use Disclosure}
  The initial manuscript was prepared and provided by the authors.
  ChatGPT (OpenAI, GPT-6.2) was used under author-provided instructions to assist with analytical derivations, checking the calculations in the examples, verifying the main results, reviewing the relevant literature and checking the accuracy of references, preparing figures using Python, and editing the manuscript.
  The authors are responsible for independently verifying the results and ensuring the reproducibility of the calculations and the accuracy and scientific integrity of the final manuscript.

	\section*{Data Availability}
	No experimental data were generated in this study.
	All analytical expressions required to reproduce the figures are provided in this article.
	
	
	\appendix
	\section{Proofs of the main results}
	\label{app:proofs}
	
	
	\subsection{Proof of Proposition~\ref{prop:full-unitary}}
	Write $M=M_\rho(A,B)=V|M|$ and let $P$ project onto $\operatorname{supp}|M|$.
	For every unitary $U$, the trace norm inequality gives $|\Tr(UM)|\leqslant\|M\|_1$.
	In finite dimension, the inverse polar partial isometry extends to a unitary $U_\star$ satisfying $U_\star VP=P$.
	Since $|M|=P|M|$, this yields
	\begin{align}
		\Tr(U_\star M)=\Tr|M|=\|M\|_1,
	\end{align}
	which proves Eq.~\eqref{eq:full-unitary-value}, including $M=0$.
	This is the standard trace norm variational formula~\cite{Bhatia1997}.
	
	For the saturation condition, define
	\begin{align}
		X
		=
		\widetilde A_\rho\sqrt{\rho},
		\quad
		Y
		=
		\widetilde B_\rho\sqrt{\rho},
	\end{align}
	and set
	$a=\Var_\rho(A)>0$ and
	$b=\Var_\rho(B)>0$.
	Equality in Eq.~\eqref{eq:full-unitary-saturation}
	holds if and only if the Hilbert-Schmidt Cauchy-Schwarz inequality is saturated for some unitary $U$, equivalently,
	\begin{align}
		UY=\lambda X
	\end{align}
	for some nonzero $\lambda\in\mathbb C$.
	Taking norms gives
	$|\lambda|^2=b/a$, while taking right Gram operators gives
	\begin{align}
		Y^\dagger Y
		=
		\frac{b}{a}X^\dagger X.
	\end{align}
	This is equivalent to Eq.~\eqref{eq:right-Gram}.
	
	Conversely, suppose Eq.~\eqref{eq:right-Gram} holds.
	Writing the polar decompositions $X=Q_X|X|$ and $Y=Q_Y|Y|$, one obtains
	\begin{align}
		|Y|
		=
		\sqrt{\frac{b}{a}}\,|X|.
	\end{align}
	Here the right support of an operator is the orthogonal complement of its kernel, and its left support is its range.
	Hence $X$ and $Y$ have the same right support and the same rank.
	The partial isometry $Q_X Q_Y^\dagger$, from the left support of $Y$ to that of $X$, extends in finite dimension to a unitary $U$ on $\Hil$.
	For this extension,
	\begin{align}
		UY
		=
		\sqrt{\frac{b}{a}}\,X,
	\end{align}
	so the Cauchy-Schwarz inequality is saturated.
	Finally, let $\rho=|\psi\rangle\langle\psi|$.
	Then
	\begin{align}
		M_\rho(A,B)
		=
		|\widetilde B_\rho\psi\rangle
		\langle\widetilde A_\rho\psi|
	\end{align}
	has rank at most one, and
	\begin{align}
		\|M_\rho(A,B)\|_1
		=
		\|\widetilde A_\rho|\psi\rangle\|\,
		\|\widetilde B_\rho|\psi\rangle\|.
	\end{align}
	Therefore
	\begin{align}
		\|M_\rho(A,B)\|_1^2
		=
		\Var_\rho(A)\Var_\rho(B),
	\end{align}
	including the case in which either variance vanishes.
	
	For completeness, consider an arbitrary state with $a=\Var_\rho(A)>0$ and $b=\Var_\rho(B)>0$ to prove Eq.~\eqref{eq:Gram-fidelity}.
	Write $X=\tA\sqrt\rho=Q_X|X|$ and $Y=\tB\sqrt\rho=Q_Y|Y|$, and set $G_A=X^\dagger X/a$ and $G_B=Y^\dagger Y/b$.
	Then
	\begin{align}
		M=YX^\dagger
		=\sqrt{ab}\,Q_Y\sqrt{G_B}\sqrt{G_A}Q_X^\dagger.
	\end{align}
	The partial isometries $Q_X$ and $Q_Y$ preserve the nonzero singular values of the middle product on its right and left supports.
	Consequently, $\|M\|_1=\sqrt{ab}\|\sqrt{G_B}\sqrt{G_A}\|_1$.
	Squaring gives Eq.~\eqref{eq:Gram-fidelity}; the usual condition $F(G_A,G_B)=1$ if and only if $G_A=G_B$ recovers Eq.~\eqref{eq:right-Gram}~\cite{Uhlmann1976,Watrous2018}.
	
	
	\subsection{Proof of Theorem~\ref{thm:polar} and Corollary~\ref{cor:selected-command}}
	\label{app:selected-command}
	
	Write $M=M_\rho(A,B)=V|M|$ and let $P$ be its right support projection as in Sec.~\ref{sec:overlap}.
	For $M=0$, $P=V=0$ and all the statements hold with $a_{\Rot}(M)=0$.
	Assume henceforth that $M\neq0$.
	The upper bound in Eq.~\eqref{eq:restricted-bound} follows from $\Rot\subseteq\mathcal U(\Hil)$ and Prop.~\ref{prop:full-unitary}.
	
	For any unitary $U$ and phase $\phi$, define
	\begin{align}
		S=e^{-\iu\phi}UVP,\quad T=PS,\quad D=S-P.
	\end{align}
	These operators act on $\Hil$ and vanish on $P^\perp\Hil$.
	Since $S^\dagger S=P$, $T=PTP$, and $D=DP$, direct multiplication gives
	\begin{align}
		D^\dagger D
		&=S^\dagger S-S^\dagger P-PS+P\\
		&=2(P-\operatorname{Re}T)
		\leqslant\|D\|_\infty^2P,
		\label{eq:selected-command-identity}
	\end{align}
	where $\operatorname{Re}T=(T+T^\dagger)/2$.
	The final inequality follows by restricting $D^\dagger D$ to $P\Hil$.
	In particular, $P-\operatorname{Re}T$ is positive semidefinite.
	Also, $|M|=P|M|P$ and
	\begin{align}
		\Tr(T|M|)=e^{-\iu\phi}\Tr(UM).
	\end{align}
	Taking the trace of Eq.~\eqref{eq:selected-command-identity} against $|M|$ gives
	\begin{align}\label{eq:polar-lower}
		\operatorname{Re}\left[e^{-\iu\phi}\Tr(UM)\right]
		\geqslant\left(1-\frac{\|D\|_\infty^2}{2}\right)\|M\|_1.
	\end{align}
	This step uses positivity, not commutation with $|M|$.
	Because a modulus is nonnegative and at least the real part, taking the positive part before squaring yields
	\begin{align}
		|\Tr(UM)|^2
		\geqslant\left(1-\frac{\|D\|_\infty^2}{2}\right)_+^2\|M\|_1^2.
	\end{align}
	The norm in Eq.~\eqref{eq:polar-distance} is continuous on the compact set $\Rot\times[0,2\pi]$.
	Choosing a minimizing pair $(U,\phi)$ proves the lower bound in Eq.~\eqref{eq:restricted-bound}.
	
	If $a_{\Rot}(M)=0$, the two sides of Eq.~\eqref{eq:restricted-bound} coincide.
	Conversely, suppose $\mathcal B_{\Rot,\rho}(A,B)=\|M\|_1^2$.
	Compactness supplies $U\in\Rot$ with $|\Tr(UM)|=\|M\|_1$.
	Choose $\phi$ so that $e^{-\iu\phi}\Tr(UM)=\|M\|_1$, and define $S,T,D$ as above.
	Then
	\begin{align}\label{eq:zero-positive}
		\Tr[(P-\operatorname{Re}T)|M|]=0.
	\end{align}
	On $P\Hil$, the first factor is positive semidefinite and $|M|$ is strictly positive.
	Indeed, conjugating the first factor by $|M|^{1/2}$ gives a positive operator with zero trace, hence zero, and $|M|^{1/2}$ is invertible on this subspace.
	Thus $P-\operatorname{Re}T=0$.
	Equation~\eqref{eq:selected-command-identity} now implies $D^\dagger D=0$, so $D=0$ and $a_{\Rot}(M)=0$.
	
	For rank one, write $M=s|v\rangle\langle w|$, where $s=\|M\|_1>0$ and $|v\rangle,|w\rangle$ are unit vectors.
	Then $V=|v\rangle\langle w|$ and $P=|w\rangle\langle w|$.
	Define $m_{\Rot}=\max_{U\in\Rot}|\langle w|U|v\rangle|\in[0,1]$.
	Since $D=D|w\rangle\langle w|$,
	\begin{align}
		\|D\|_\infty^2
		&=\|e^{-\iu\phi}U|v\rangle-|w\rangle\|^2\\
		&=2-2\operatorname{Re}\left[e^{-\iu\phi}\langle w|U|v\rangle\right].
	\end{align}
	Optimizing the phase and then the unitary gives
	\begin{align}
		a_{\Rot}(M)^2=2(1-m_{\Rot}),\quad
		\mathcal B_{\Rot,\rho}(A,B)=s^2m_{\Rot}^2.
	\end{align}
	These identities prove Eq.~\eqref{eq:rank-one-exactness} and $a_{\Rot}(M)^2/2\leqslant1$.
	For pure $\rho$, the matrix $\tB\rho\tA^\dagger$ has rank at most one.
	Prop.~\ref{prop:full-unitary} gives $\|M\|_1^2=\Var_\rho(A)\Var_\rho(B)$, so division by the nonzero product proves Eq.~\eqref{eq:pure-state-restricted-exactness}.
	
	Finally, a unitary $W$ satisfying $WVP=P$ exists by extending the inverse isometry from $VP\Hil$ onto $P\Hil$ to their orthogonal complements of equal dimension.
	For the $U,\phi,\epsilon$ in Cor.~\ref{cor:selected-command},
	\begin{align}
		D=e^{-\iu\phi}UVP-P=(e^{-\iu\phi}U-W)VP,
	\end{align}
	so $\|D\|_\infty\leqslant\epsilon$.
	Equation~\eqref{eq:polar-lower}, with the same step of taking the positive part, proves Eq.~\eqref{eq:selected-command-bound}.
	No optimization over $U$ is required for this sufficient estimate.

	To prove Eq.~\eqref{eq:singular-value-bound}, set $M_k=MP_k=V|M|P_k$, so that $\|M_k\|_1=S_k$ and $\|M-M_k\|_1=T_k$.
	The polar partial isometry of $M_k$ is $VP_k$ with initial projection $P_k$.
	Applying Eq.~\eqref{eq:polar-lower} to $M_k$, and using $|\Tr[U(M-M_k)]|\leqslant T_k$, gives
	\begin{align}
		\operatorname{Re}[e^{-\iu\phi}\Tr(UM)]
		\geqslant\left(1-\frac{\|D_k\|_\infty^2}{2}\right)S_k-T_k,
	\end{align}
	where $D_k=(e^{-\iu\phi}UV-\id)P_k$.
	For each $k$, choose a minimizing pair in Eq.~\eqref{eq:truncated-distance}, take the positive part, and square the resulting bound on $|\Tr(UM)|$.
	Maximizing over $U\in\Rot$ and then taking the maximum of these $r$ lower bounds proves Eq.~\eqref{eq:singular-value-bound}.
	This argument holds for any ordered choice of singular vectors when singular values are degenerate.
	For a fixed implemented unitary $\widehat U$ and the phases in Eq.~\eqref{eq:truncated-fixed-error}, the triangle inequality gives $\|D_k\|_\infty\leqslant\epsilon_k+\gamma$ because $VP_k$ is a partial isometry.
	Taking the positive part and squaring for each $k$ proves Eq.~\eqref{eq:truncated-calibration-bound}.

	\subsection{Comparison with a compressed estimate}
	\label{app:compressed}
	
	Using the same polar factors, define the compressed deviation
	\begin{align}\label{eq:compressed-distance}
		d_{\Rot}(M)
		=\min_{\substack{U\in\Rot\\\phi\in[0,2\pi]}}
		\|Pe^{-\iu\phi}UVP-P\|_\infty.
	\end{align}
	For a fixed pair $(U,\phi)$, use $S,T,D$ from Appendix~\ref{app:selected-command}.
	Equation~\eqref{eq:selected-command-identity} and $T-P=PD$ imply
	\begin{align}
		\frac{\|D\|_\infty^2}{2}
		&=\|P-\operatorname{Re}T\|_\infty\\
		&\leqslant\|P-T\|_\infty
		\leqslant\|D\|_\infty.
	\end{align}
	The first inequality uses $\|\operatorname{Re}X\|_\infty\leqslant\|X\|_\infty$.
	Taking minima gives
	\begin{align}\label{eq:deviation-comparison}
		\frac{a_{\Rot}(M)^2}{2}\leqslant d_{\Rot}(M)\leqslant a_{\Rot}(M).
	\end{align}
	Consequently, the bound obtained from the compressed deviation is no stronger:
	\begin{align}
		(1-d_{\Rot}(M))_+^2\|M\|_1^2
		&\leqslant\left(1-\frac{a_{\Rot}(M)^2}{2}\right)_+^2\|M\|_1^2\label{eq:compressed-comparison}\\
		&\leqslant\mathcal B_{\Rot,\rho}(A,B).
		\label{eq:compressed-bound}
	\end{align}
	For rank one, the scalar phase optimization gives $d_{\Rot}(M)=1-m_{\Rot}=a_{\Rot}(M)^2/2$, with $m_{\Rot}$ defined in the preceding proof.
	For $M=0$, $a_{\Rot}(M)=d_{\Rot}(M)=0$.
	Thus both estimates are exact at rank at most one, and Eq.~\eqref{eq:deviation-comparison} shows that their conditions for zero deviation coincide at every rank.
	The compressed deviation does not bound the norm in Eq.~\eqref{eq:selected-command-error}, which is evaluated without projecting the output, and cannot be substituted for $\epsilon$ there.
	
	\subsection{Estimates for matrices of rank two and their limitations}
	\label{app:rank-two}
	For Eq.~\eqref{eq:rank-two-operators}, the diagonal entries of $A$ and $B$ vanish, so both means in $\rho=\id/2$ are zero.
	One has $A^\dagger A=\id$ and $B^\dagger B=\operatorname{diag}(1/4,1)$.
	Thus $\Var_\rho(A)=1$, $\Var_\rho(B)=5/8$, and multiplication gives Eq.~\eqref{eq:rank-two-M}.
	Moreover, $BB^\dagger=\operatorname{diag}(1,1/4)$, which verifies that $B$ is nonnormal.
	The polar factors are
	\begin{align}
		|M|=\operatorname{diag}(1/2,1/4),\quad
		V=e^{\iu\alpha\sigma_z},\quad P=\id.
	\end{align}
	Writing $s=\alpha-\theta$ gives
	\begin{align}\label{eq:rank-two-overlap}
		C_\rho^{U_\theta}(A,B)
		&=\frac12e^{\iu s}+\frac14e^{-\iu s}
		=\frac34\cos s+\frac{\iu}{4}\sin s,\\
		|C_\rho^{U_\theta}(A,B)|^2
		&=\frac{5+4\cos(2s)}{16}.
	\end{align}
	The allowed interval is $h\leqslant s\leqslant\alpha+\beta\leqslant\pi/2$.
	The last expression decreases on this interval, proving the optimum at $\theta=\beta$.
	
	For completeness, the phase optimization in $a_{\Rot_\beta}(M)$ can be done without evaluating the overlap.
	Since $P=\id$, the compressed deviation $d_{\Rot_\beta}(M)$ has the same value.
	For fixed $s\in[0,\pi/2]$, the squared operator norm is
	\begin{align}
		&\left\|e^{-\iu\phi}\operatorname{diag}(e^{\iu s},e^{-\iu s})-\id\right\|_\infty^2\nonumber\\
		=&2-2\min\{\cos(s-\phi),\cos(s+\phi)\}.
	\end{align}
	Since
	\begin{align}
		&\min\{\cos(s-\phi),\cos(s+\phi)\}\\
		=&\cos s\cos\phi-|\sin s\sin\phi|
		\leqslant\cos s,
	\end{align}
	the minimum norm is $2\sin(s/2)$, attained at $\phi=0$.
	Minimizing over the allowed $s$ proves Eq.~\eqref{eq:rank-two-comparison}.
	The same eigenphase calculation gives $\|U_\beta-W\|_\infty=2\sin(h/2)$.
	Consequently, Eq.~\eqref{eq:selected-command-bound} gives $9\cos^2h/16$, and
	\begin{align}
		\frac{5+4\cos(2h)}{16}-\frac9{16}\cos^2h
		=\frac1{16}\sin^2h.
	\end{align}
	The compressed bound in Eq.~\eqref{eq:compressed-bound} is $9(1-2\sin(h/2))_+^2/16$ and vanishes when $h\geqslant\pi/3$, whereas the bound in Eq.~\eqref{eq:restricted-bound} stays positive for $h<\pi/2$.
	The error estimate uses the known angle difference; the exact overlap is used only to assess its conservatism.
	
	To include the stated generator perturbation, let $H=\beta\sigma_z$.
	For Hermitian $H,K$, Duhamel's formula reads
	\begin{align}
		e^{-\iu(H+K)}-e^{-\iu H}
		=-\iu\int_0^1
		e^{-\iu(1-t)(H+K)}K e^{-\iu tH}\,dt.
	\end{align}
	Both exponential factors in the integrand are unitary.
	Hence $\|\widehat U_\beta-U_\beta\|_\infty\leqslant\|K\|_\infty\leqslant\gamma$, and the triangle inequality gives
	\begin{align}
		\|\widehat U_\beta-W\|_\infty
		\leqslant 2\sin(h/2)+\gamma.
	\end{align}
	Applying Cor.~\ref{cor:selected-command} proves Eq.~\eqref{eq:rank-two-generator-bound}.
	The statement holds for every allowed $K$, but does not optimize the control setting or the perturbation.
	
	A different family of matrices of rank two shows a limitation shared by the two norm estimates.
	On $\mathbb C^2$, take $\rho=\id/2$, $A=\left(\begin{smallmatrix}0&1\\1&0\end{smallmatrix}\right)$,
	$B_\eta=\left(\begin{smallmatrix}0&1\\-\eta&0\end{smallmatrix}\right)$, and $\Rot=\{\id\}$, where $0<\eta<1$.
	Both means vanish and
	\begin{align}\label{eq:small-singular-value}
		M_\eta=\frac12\operatorname{diag}(1,-\eta),\quad
		V=\operatorname{diag}(1,-1),\quad P=\id.
	\end{align}
	For every $\eta>0$,
	\begin{align}
		a_{\Rot}(M_\eta)^2
		&=d_{\Rot}(M_\eta)^2\\
		&=\min_\phi\max\{2-2\cos\phi,2+2\cos\phi\}\\
		&=2.
	\end{align}
	Here $P=\id$ and $W=V^\dagger$, so the smallest admissible $\epsilon$ in Eq.~\eqref{eq:selected-command-error} is also $\sqrt2$.
	Both norm estimates therefore give zero, whereas
	\begin{align}
		\mathcal B_{\Rot,\rho}(A,B_\eta)&=\frac{(1-\eta)^2}{4},\\
		\frac{\mathcal B_{\Rot,\rho}(A,B_\eta)}{\|M_\eta\|_1^2}
		&=\left(\frac{1-\eta}{1+\eta}\right)^2\longrightarrow1
		\quad(\eta\longrightarrow0^+).
	\end{align}
	At $\eta=0$, the right support becomes one dimensional and $a_{\Rot}(M_0)=d_{\Rot}(M_0)=0$.
	Thus small nonzero singular values can make these unweighted operator norm estimates conservative, and a change of support can make the deviation discontinuous.
	Neither estimate on the full support is an approximation weighted by singular values.

	For the same family, $P_1=\operatorname{diag}(1,0)$, $a_1=0$, $S_1=1/2$, and $T_1=\eta/2$.
	Equation~\eqref{eq:singular-value-bound} therefore gives $(1-\eta)^2/4$, equal to the exact restricted maximum.
	Moreover, if the implemented unitary satisfies $\|\widehat U-\id\|_\infty\leqslant\gamma$, Eq.~\eqref{eq:truncated-calibration-bound} with $k=1$ yields
	\begin{align}
		|C_\rho^{\widehat U}(A,B_\eta)|^2
		\geqslant\frac14\left(1-\frac{\gamma^2}{2}-\eta\right)_+^2.
	\end{align}
	This is positive for $\gamma<\sqrt{2(1-\eta)}$, even though the estimate on the full support already vanishes at the nominal setting.

	\subsection{Global covering estimate}
	\label{app:covering}
	For a nonempty compact unitary family $\Rot$, define the covering radius modulo a global phase
	\begin{align}\label{eq:covering-radius}
		r(\Rot)=\max_{W\in\mathcal U(\Hil)}
		\min_{\substack{U\in\Rot\\\phi\in[0,2\pi]}}
		\|U-e^{\iu\phi}W\|_\infty.
	\end{align}
	The extrema are attained by compactness and continuity.
	For a unitary $W$ satisfying $WVP=P$, the definition supplies $U,\phi$ with
	$\|e^{-\iu\phi}U-W\|_\infty\leqslant r(\Rot)$.
	Since $\|VP\|_\infty\leqslant1$, Cor.~\ref{cor:selected-command} immediately yields
	\begin{align}\label{eq:covering-bound}
		\mathcal B_{\Rot,\rho}(A,B)
		\geqslant\left(1-\frac{r(\Rot)^2}{2}\right)_+^2\|M_\rho(A,B)\|_1^2.
	\end{align}
	The multiplicative factor is independent of the operators and state, but the selected $U$ may depend on $M_\rho(A,B)$.
	Thus Eq.~\eqref{eq:covering-bound} is a pointwise estimate and does not by itself identify one unitary whose overlap obeys that bound throughout a preparation class.
	It can also be uninformative for a restricted control family.
	In particular, both $\Rot_4$ and $\Rot_{23}$ fix $|1\rangle$.
	Choose any unitary $W$ such that $W|1\rangle=|2\rangle$.
	For every $U$ in either family and every $\phi$,
	\begin{align}
		\|U-e^{\iu\phi}W\|_\infty
		&\geqslant\|(U-e^{\iu\phi}W)|1\rangle\|\\
		&=\||1\rangle-e^{\iu\phi}|2\rangle\|=\sqrt2.
	\end{align}
	Thus their covering radii are at least $\sqrt2$, and Eq.~\eqref{eq:covering-bound} gives zero in both examples.
	The bounds for these models are instead obtained from their explicit overlap formulas.
	
	\subsection{Proof of Theorem~\ref{thm:hierarchy}}
	The nominal family $\Rot_0$ is compact because it is the continuous image of
	$\mathcal K$ under $g\mapsto U(g,e_0)$.
	Define the continuous function
	$f(\rho,U)=|C_\rho^U(A,B)|^2$ on the compact set
	$\mathcal S\times\Rot_0$.
	Prop.~\ref{prop:fixed} gives, for each
	$\rho\in\mathcal S$,
	\begin{align}
		\Var_\rho(A)\Var_\rho(B)
		\geqslant\max_{U\in\Rot_0}f(\rho,U).
	\end{align}
	Taking the minimum over $\rho$ proves the first inequality in Eq.~\eqref{eq:hierarchy}.
	For completeness, the weak minimax inequality follows directly from the order
	properties of minima and maxima.
	For every fixed $(\rho,U)$,
	\begin{align}
		\min_{\sigma\in\mathcal S}f(\sigma,U)
		\leqslant f(\rho,U)
		\leqslant\max_{V\in\Rot_0}f(\rho,V).
	\end{align}
	Maximizing the left side over $U$ and then minimizing the right-hand
	side over $\rho$ gives $L_{\rm rob}\leqslant L_{\rm ad}$.
	No convexity assumption is used.
	Since the nominal offset $e_0$ belongs to $\mathcal E$, for each control setting
	$g\in\mathcal K$,
	\begin{align}
		\min_{\substack{\rho\in\mathcal S\\e\in\mathcal E}}
		|C_\rho^{U(g,e)}(A,B)|^2
		&\leqslant\min_{\rho\in\mathcal S}|C_\rho^{U(g,e_0)}(A,B)|^2.
	\end{align}
	Maximizing over $g$ proves $L_{\rm cal}\leqslant L_{\rm rob}$.
	Compactness
	and continuity ensure that all extrema in Eq.~\eqref{eq:hierarchy} are
	attained.
	
	\subsection{Proofs of the preparation class bounds}
	We first prove Prop.~\ref{prop:preparation-class-positivity}.
	By the variance definition above,
	\begin{align}
		\label{eq:app-zero-var}
		\Var_\rho(X)=\|\widetilde X_\rho\sqrt\rho\|_2^2.
	\end{align}
	The support $\operatorname{supp}\rho$ is the orthogonal complement of
	$\ker\rho$, equivalently the range of $\sqrt\rho$.
	Thus
	$\Var_\rho(X)=0$ if and only if
	\begin{align}
		\label{eq:app-support-scalar}
		(X-\langle X\rangle_\rho\id)|\psi\rangle=0
		\quad\text{for every }|\psi\rangle\in\operatorname{supp}\rho.
	\end{align}
	In other words, $X$ must act as the scalar
	$\langle X\rangle_\rho$ on the support of $\rho$.
	If $\mathcal S$ intersects $Z(A)\cup Z(B)$, one factor
	of the product vanishes at an allowed state, so the minimum product is zero.
	In this case, at least one of $v_{\mathcal S}(A)$ and $v_{\mathcal S}(B)$ is zero, and Eq.~\eqref{eq:gap-product} follows from nonnegativity.
	Conversely, assume the intersection is empty.
	The maps
	$\rho\mapsto\Var_\rho(A)$ and $\rho\mapsto\Var_\rho(B)$ are continuous.
	They are strictly positive on the compact set $\mathcal S$, and hence attain
	positive minima $v_{\mathcal S}(A)$ and $v_{\mathcal S}(B)$.
	For every
	$\rho\in\mathcal S$,
	\begin{align}
		\Var_\rho(A)\Var_\rho(B)
		\geqslant v_{\mathcal S}(A)v_{\mathcal S}(B)>0.
	\end{align}
	This proves both directions of Eq.~\eqref{eq:preparation-class-positivity} and the estimate~\eqref{eq:gap-product}.
	To prove Cor.~\ref{cor:minimum-eigenvalue-bound}, let $X\in\mathcal B(\Hil)$ and
	$\mu=\Tr(\rho X)$.
	Direct expansion gives, for every $z\in\mathbb C$,
	\begin{align}
		&\Tr\{\rho(X-z\id)^\dagger(X-z\id)\}\\
		&=\Tr(\rho X^\dagger X)-z\mu^*-z^*\mu+|z|^2\\
		&=\Var_\rho(X)+|z-\mu|^2.
		\label{eq:app-complete-square}
	\end{align}
	Therefore
	\begin{align}
		\label{eq:app-var-min}
		\Var_\rho(X)=\min_{z\in\mathbb C}
		\Tr\{\rho(X-z\id)^\dagger(X-z\id)\}.
	\end{align}
	If $\rho\geqslant(\varepsilon/d)\id$, then for every $z$,
	\begin{align}
		\Tr\{\rho(X-z\id)^\dagger(X-z\id)\}
		\geqslant\frac{\varepsilon}{d}\|X-z\id\|_2^2.
	\end{align}
	Minimizing both sides and using Eq.~\eqref{eq:HS-distance} yields
	\begin{align}
		\Var_\rho(X)
		\geqslant
		\frac{\varepsilon}{d}
		\operatorname{d}_{\rm HS}(X,\mathbb C\id)^2.
	\end{align}
	Applying this inequality to $A$ and $B$, and multiplying the two nonnegative estimates, proves Eq.~\eqref{eq:minimum-eigenvalue-bound}.
	The combined bound in Eq.~\eqref{eq:combined} follows because its three terms
	are separately valid lower bounds for the same quantity
	$\Gamma_{\mathcal S}(A,B)$.
	The first is Eq.~\eqref{eq:gap-product}, the
	second is Robertson's relation minimized over $\mathcal S$, and the third is
	the first inequality in Eq.~\eqref{eq:hierarchy}.
	The maximum of valid lower bounds is again a valid lower bound.
	For non-Hermitian $A$ or $B$, the Robertson term is not used.
	If $\id\in\Rot$ and $A,B$ are Hermitian, then
	\begin{align}
		|C_\rho^{\id}(A,B)|^2
		&\geqslant|\operatorname{Im}C_\rho^{\id}(A,B)|^2\\
		&=\frac14\left|\Tr\bigl(\rho(-\iu[A,B])\bigr)\right|^2.
	\end{align}
	Minimizing over $\mathcal S$ and including $U=\id$ in the control maximization shows that both $L_{\rm ad}$ and $L_{\rm rob}$ dominate $\kappa_{\mathcal S}^2/4$.
	This argument need not apply to $L_{\rm cal}$ because the implemented unitary may differ from the identity when the offset is nonzero.
	
	An explicit example separates positivity of the variance product from positivity of the overlap.
	On $\mathbb C^2$, let $A=|0\rangle\langle1|$, $B=|1\rangle\langle0|$, and $\mathcal S=\{\id/2\}$, with $|0\rangle,|1\rangle$ orthonormal.
	Both means vanish and both variances equal $1/2$, but $M=B(\id/2)A^\dagger=B^2/2=0$.
	Thus $\Gamma_{\mathcal S}=1/4$, whereas every overlap vanishes, even without restricting the unitary group.
	
	\subsection{Angular minimization}
	\label{app:angular-minimax}
	The calibration calculations for the rotation families use the same elementary minimization.
	For a period $T$ with $0<T\leqslant\pi$, define
	\begin{align}
		q_T(x)&=\min_{k\in\mathbb Z}|x-kT|\in[0,T/2],\\
		h_T(x)&=\sin^2 q_T(x).
	\end{align}
	Here $x$ is an angle and $q_T(x)$ is its distance to the nearest zero in the set $T\mathbb Z$.
	For a control angle $\theta\in\mathbb R$ and an offset radius $0\leqslant\delta\leqslant T/2$, the distance function is 1-Lipschitz, so $q_T(\theta+e)\geqslant(q_T(\theta)-\delta)_+$ whenever $|e|\leqslant\delta$.
	This lower value is attained by moving from $\theta$ toward a nearest zero by the distance $\min\{\delta,q_T(\theta)\}$.
	Since $\sin^2 x$ increases on $[0,T/2]\subseteq[0,\pi/2]$, it follows that
	\begin{align}\label{eq:angular-inner-minimum}
		\min_{|e|\leqslant\delta}h_T(\theta+e)
		=\sin^2\bigl((q_T(\theta)-\delta)_+\bigr).
	\end{align}
	The largest possible $q_T(\theta)$ is $T/2$, attained at the midpoints between consecutive zeros.
	Consequently,
	\begin{align}\label{eq:angular-minimax-general}
		\max_{\theta\in[0,2\pi]}\min_{|e|\leqslant\delta}h_T(\theta+e)
		=\sin^2(T/2-\delta).
	\end{align}
	The interval $[0,2\pi]$ contains a midpoint for every $T$ in the stated range.
	For $0\leqslant\delta<T/2$, the maximizing angles satisfy $\theta=T/2\pmod T$.
	At $\delta=T/2$, Eq.~\eqref{eq:angular-inner-minimum} vanishes for every $\theta$.
	
	\subsection{Verification of the four-level example}
	\label{app:strict-example}
	For $j=1,2$, the diagonal matrix elements
	$\langle j|A|j\rangle$ and $\langle j|B|j\rangle$ vanish.
	Moreover,
	\begin{align}
		A|1\rangle=A|2\rangle=|3\rangle,
		\quad B|1\rangle=|3\rangle,
		\quad B|2\rangle=|4\rangle.
	\end{align}
	It follows directly from the variance definition that
	\begin{align}
		\Var_{\rho_j}(A)=\Var_{\rho_j}(B)=1,
		\quad j=1,2.
	\end{align}
	The action of Eq.~\eqref{eq:strict-example-U} on
	$\operatorname{span}\{|3\rangle,|4\rangle\}$ is
	\begin{align}
		U_\theta|3\rangle
		&=\cos\theta|3\rangle-\sin\theta|4\rangle,\\
		U_\theta|4\rangle
		&=\sin\theta|3\rangle+\cos\theta|4\rangle.
	\end{align}
	Therefore
	\begin{align}
		C_{\rho_1}^{U_\theta}(A,B)&=\langle3|U_\theta|3\rangle=\cos\theta,\\
		C_{\rho_2}^{U_\theta}(A,B)&=\langle3|U_\theta|4\rangle=\sin\theta,
	\end{align}
	which proves Eq.~\eqref{eq:strict-example-overlaps}.
	For each state, the squared overlap can be made equal to one, and hence
	\begin{align}
		L_{\rm ad}(\mathcal S_2,\Rot_4)
		=\min\{\max_\theta\cos^2\theta,
		\max_\theta\sin^2\theta\}=1.
	\end{align}
	For one control setting used for both states, set
	$h(x)=\min\{\cos^2x,\sin^2x\}$.
	The inequality
	$h(x)\leqslant1/2$, with equality precisely when
	$x=\pi/4\pmod{\pi/2}$, gives
	\begin{align}
		L_{\rm rob}(\mathcal S_2,\Rot_4)
		=\max_\theta h(\theta)=\frac12.
	\end{align}
	
	With calibration error, the remaining optimization is
	\begin{align}
		\label{eq:app-strict-cal}
		L_{\rm cal}(\mathcal S_2,\mathcal K_4,\mathcal E_\delta)
		=\max_\theta\min_{|e|\leqslant\delta}h(\theta+e).
	\end{align}
	The function $h(x)=\min\{\cos^2x,\sin^2x\}$ equals $h_T(x)$ from Appendix~\ref{app:angular-minimax} with $T=\pi/2$.
	Equation~\eqref{eq:angular-minimax-general} therefore gives
	\begin{align}
		L_{\rm cal}(\mathcal S_2,\mathcal K_4,\mathcal E_\delta)
		=\sin^2\left(\frac\pi4-\delta\right).
	\end{align}
	The optimizer and the endpoint with value zero follow from the same argument.
	For $0<\delta\leqslant\pi/4$, this value is strictly smaller than $1/2$, proving Eq.~\eqref{eq:strict-hierarchy-example}.
	
	To check the dependence on the preparation domain, let $\mathcal S_{\rm mix}=\{\sigma_t=t\rho_1+(1-t)\rho_2:0\leqslant t\leqslant1\}$ be the convex hull of $\mathcal S_2$.
	The means still vanish and both variances remain one, while
	\begin{align}
		C_{\sigma_t}^{U_\theta}(A,B)=t\cos\theta+(1-t)\sin\theta.
	\end{align}
	For fixed $t$, maximizing the squared overlap over $\theta$ gives $t^2+(1-t)^2$.
	Its minimum is $1/2$ at $t=1/2$, so $L_{\rm ad}(\mathcal S_{\rm mix},\Rot_4)=1/2$.
	The common setting $\theta=\pi/4$ gives a squared overlap $1/2$ for every $t$.
	Together with the weak minimax inequality, this proves $L_{\rm rob}(\mathcal S_{\rm mix},\Rot_4)=1/2$.
	
	\subsection{Details for the depolarized qutrit model}
	\label{app:qutrit-details}
	Set
	$a_p=1-2p/3$ and $b_p=p/3$, so that
	$\rho_p=\operatorname{diag}(a_p,b_p,b_p)$.
	From the matrices in
	Eq.~\eqref{eq:qutrit-AB},
	\begin{align}
		A^2=\operatorname{diag}(1,1,0),
		\quad B^2=\operatorname{diag}(1,0,1),
	\end{align}
	and the diagonal entries of $A$ and $B$ vanish.
	Hence
	\begin{align}
		\langle A\rangle_{\rho_p}&=\langle B\rangle_{\rho_p}=0,\\
		\Var_{\rho_p}(A)&=\Var_{\rho_p}(B)=a_p+b_p=1-p/3.
	\end{align}
	The centered operators are therefore $A$ and $B$ themselves.
	To compute the overlap, note that
	for any implemented angle $\vartheta\in\mathbb R$,
	$B|1\rangle=|3\rangle$,
	$R_{23}(\vartheta)|3\rangle=\sin\vartheta|2\rangle+
	\cos\vartheta|3\rangle$, and
	$A|2\rangle=-\iu|1\rangle$.
	The other diagonal matrix elements contributing
	to the trace vanish.
	Consequently,
	\begin{align}
		\label{eq:app-qutrit-C}
		C_{\rho_p}^{R_{23}(\vartheta)}(A,B)
		=-\iu a_p\sin\vartheta.
	\end{align}
	This proves Eqs.~\eqref{eq:q-exact}--\eqref{eq:q-overlap} by taking
	$\vartheta=0$ or an arbitrary control angle.
	For the minimum eigenvalue bound, the eigenvalues of $\rho_p$ are
	$a_p,b_p,b_p$, and hence
	$\rho_p\geqslant(p/3)\id$.
	Both $A$ and $B$ are traceless, and
	\begin{align}
		\operatorname{d}_{\rm HS}(A,\mathbb C\id)^2
		&=\Tr(A^2)=2,\\
		\operatorname{d}_{\rm HS}(B,\mathbb C\id)^2
		&=\Tr(B^2)=2.
	\end{align}
	For $p>0$, Cor.~\ref{cor:minimum-eigenvalue-bound} with $\varepsilon=p$ therefore gives
	$4p^2/9$; at $p=0$, the same expression is zero and the asserted lower
	bound follows directly from nonnegativity.
	The overlap bound for the full unitary group and this minimum eigenvalue bound are equal when
	\begin{align}
		(1-2p/3)^2=4p^2/9.
	\end{align}
	Both sides have nonnegative square roots on $[0,1]$, so the equality reduces
	to $1-2p/3=2p/3$, whose solution is $p=3/4$.
	For $\delta=\pi/6$, the bound robust to calibration error and the minimum eigenvalue bound are equal when
	\begin{align}
		\frac34(1-2p/3)^2=\frac{4p^2}{9}.
	\end{align}
	Taking the nonnegative square root gives
	$\frac{\sqrt{3}}{2}(1-2p/3)=2p/3$, and hence
	\begin{align}
		p=\frac{3\sqrt{3}}{4+2\sqrt{3}}.
	\end{align}
	For the interval $p\in[p_0,p_1]$, fix the arguments as in Eq.~\eqref{eq:q-adrob} and abbreviate the two quantities as $L_{\rm ad}$ and $L_{\rm rob}$ in the following calculation.
	Equation~\eqref{eq:app-qutrit-C} gives
	\begin{align}
		L_{\rm ad}
		&=\min_{p\in[p_0,p_1]}\max_\theta a_p^2\sin^2\theta
		=\min_{p\in[p_0,p_1]}a_p^2=a_{p_1}^2,\\
		L_{\rm rob}
		&=\max_\theta\min_{p\in[p_0,p_1]}a_p^2\sin^2\theta
		=\max_\theta a_{p_1}^2\sin^2\theta=a_{p_1}^2.
	\end{align}
	The same angle $\theta=\pi/2$ attains both values, proving
	Eq.~\eqref{eq:q-adrob}.
	With calibration error $e$, set $\vartheta=\theta+e$.
	Since
	$a_p\geqslant1/3>0$ and decreases on $[0,1]$,
	\begin{align}
		\min_{p\in[p_0,p_1]}a_p^2=a_{p_1}^2.
	\end{align}
	Since $p$ and $e$ range over a Cartesian product and both factors are nonnegative, for every fixed $\theta$ we have
	\begin{align}
		\min_{\substack{p\in[p_0,p_1]\\ |e|\leqslant\delta}}
		a_p^2\sin^2(\theta+e)
		=a_{p_1}^2\min_{|e|\leqslant\delta}\sin^2(\theta+e).
	\end{align}
	It remains to evaluate
	\begin{align}
		\label{eq:app-angle-minimax}
		\max_{\theta\in[0,2\pi]}
		\min_{|e|\leqslant\delta}\sin^2(\theta+e),
		\quad 0\leqslant\delta\leqslant\pi/2.
	\end{align}
	Now $\sin^2x=h_\pi(x)$ in the notation of Appendix~\ref{app:angular-minimax}.
	Equation~\eqref{eq:angular-minimax-general} with $T=\pi$ gives $\sin^2(\pi/2-\delta)=\cos^2\delta$, proving Eq.~\eqref{eq:qutrit-calibration-value}.
	The same result gives precisely the optimal angles $\theta=\pi/2\pmod\pi$ for $0\leqslant\delta<\pi/2$ and all angles at $\delta=\pi/2$.
	We also verify equality in the polar decomposition bound.
	Writing $M=M_{\rho_p}(A,B)$, direct multiplication gives
	\begin{align}
		M&=B\rho_p A=-\iu a_p|3\rangle\langle2|,&
		|M|&=a_p|2\rangle\langle2|,\\
		V&=-\iu|3\rangle\langle2|,&
		P&=|2\rangle\langle2|.
	\end{align}
	For the robust setting $\theta=\pi/2$ and $|e|\leqslant\delta\leqslant\pi/2$, the overlap amplitude along the initial direction is
	\begin{align}
		\langle2|R_{23}(\pi/2+e)V|2\rangle=-\iu\cos e.
	\end{align}
	Since $\cos e\geqslant0$, the phase $e^{-\iu\phi}=\iu$ maximizes its real part.
	Keeping both output components gives
	\begin{align}
		[\iu R_{23}(\pi/2+e)VP-P]|2\rangle
		=(\cos e-1)|2\rangle-\sin e|3\rangle.
	\end{align}
	The error vanishes on the orthogonal complement of $|2\rangle$.
	For the singleton family containing the implemented gate, the phase optimization therefore gives
	\begin{align}
		a_{\{R_{23}(\pi/2+e)\}}(M)^2
		&=(\cos e-1)^2+\sin^2e\\
		&=2(1-\cos e).
	\end{align}
	The lower bound in Eq.~\eqref{eq:restricted-bound} is $a_p^2\cos^2e$, equal to the squared modulus of Eq.~\eqref{eq:app-qutrit-C} evaluated at $\vartheta=\pi/2+e$.
	Thus it is exact at every fixed $p,e$ in the stated ranges; subsequent minimization over $p,e$ gives Eq.~\eqref{eq:qutrit-calibration-value}.
	
	\subsection{Conditional interferometric reconstruction}
	\label{app:readout}
	
	We give a sufficient construction under the access assumptions in Sec.~\ref{subsec:readout-task}.
	We use the standard interferometric trace measurement~\cite{Ekert2002} with fixed unitary decompositions of $A$ and $B$ and subtract their expectation values in classical postprocessing.
	The operators $A,B$ are known, while the state and implemented offset need not be known.
	If either operator is zero, the overlap vanishes identically.
	Otherwise, let $a=\|A\|_\infty>0$ and choose a unitary extension $Q_A$ of the polar factor, so that $A=Q_A|A|$.
	Define the fixed operators
	\begin{align}
		F_{A,\pm}
		&=Q_A\left(\frac{|A|}{a}\pm\iu\sqrt{\id-\frac{|A|^2}{a^2}}\right),\\
		A&=\frac a2(F_{A,+}+F_{A,-}).
		\label{eq:readout-unitary-decomposition}
	\end{align}
	Each $F_{A,\pm}$ is unitary because the two functions of $|A|$ commute and their squared magnitudes sum to $\id$.
	The same construction gives $B=b(F_{B,+}+F_{B,-})/2$, where $b=\|B\|_\infty>0$.
	These decompositions depend only on $A,B$.
	Their existence does not imply efficient synthesis of the required reference operations on a particular device.
	
	Set $V_0=W_0=\id$, $V_\pm=F_{A,\pm}$, and $W_\pm=F_{B,\pm}$.
	For $j,k\in\{0,+,-\}$, define
	\begin{align}
		S_{jk}&=V_j^\dagger U(g,e)W_k,\\
		T_{jk}&=\Tr(\rho S_{jk}).
		\label{eq:readout-traces}
	\end{align}
	The assumed controlled operation is
	\begin{align}
		\mathsf C[U(g,e)]
		=|0\rangle\langle0|\otimes\id
		+|1\rangle\langle1|\otimes U(g,e),
	\end{align}
	with the first register an ancillary qubit.
	Starting from $|+\rangle\langle+|\otimes\rho$, where $|+\rangle=(|0\rangle+|1\rangle)/\sqrt2$, apply the controlled versions of $W_k$, the implemented unitary $U(g,e)$, and $V_j^\dagger$ in that order, all conditioned on the ancillary state $|1\rangle$.
	The resulting joint state, written in the ancillary basis, is
	\begin{align}
		\frac12\begin{pmatrix}
			\rho&\rho S_{jk}^\dagger\\
			S_{jk}\rho&S_{jk}\rho S_{jk}^\dagger
		\end{pmatrix}.
	\end{align}
	Tracing out the system gives the ancillary state
	\begin{align}\label{eq:readout-ancilla}
		\omega_{jk}=\frac12\begin{pmatrix}1&T_{jk}^*\\T_{jk}&1\end{pmatrix}.
	\end{align}
	For the ancillary Pauli matrices $X=\left(\begin{smallmatrix}0&1\\1&0\end{smallmatrix}\right)$ and $Y=\left(\begin{smallmatrix}0&-\iu\\\iu&0\end{smallmatrix}\right)$, measurements on separate copies yield
	\begin{align}\label{eq:readout-quadratures}
		\Tr(\omega_{jk}X)=\operatorname{Re}T_{jk},\quad
		\Tr(\omega_{jk}Y)=\operatorname{Im}T_{jk}.
	\end{align}
	The unknown $e$ enters through the actual gate, rather than through a choice of an $e$-dependent measured system observable.
	The circuits for the nine traces $T_{jk}$ can be specified without prior knowledge of $\rho$ or $e$.
	Each complex trace is reconstructed from separate measurements of the ancillary $X$ and $Y$ observables.
	
	Let $\mu_A=\Tr(\rho A)$ and $\mu_B=\Tr(\rho B)$.
	The same ancillary trace readout, applied to the known $F_{A,\pm}$ and $F_{B,\pm}$ without the inserted gate, gives
	\begin{align}
		\mu_A&=\frac a2\bigl[\Tr(\rho F_{A,+})+\Tr(\rho F_{A,-})\bigr],\\
		\mu_B&=\frac b2\bigl[\Tr(\rho F_{B,+})+\Tr(\rho F_{B,-})\bigr].
	\end{align}
	These additional mean estimation settings use separate copies after $g$ has been fixed and require no system measurement beyond the stated controlled reference operations and ancillary readout.
	Define, in the order $(0,+,-)$, the coefficient vectors
	\begin{align}
		\bm c_A&=(-\mu_A,a/2,a/2)^{\mathsf T},\\
		\bm c_B&=(-\mu_B,b/2,b/2)^{\mathsf T},
	\end{align}
	where $\mathsf T$ denotes ordinary transpose.
	Then $\tA=\sum_j(\bm c_A)_jV_j$ and $\tB=\sum_k(\bm c_B)_kW_k$.
	With $T$ the matrix of entries $T_{jk}$, linearity gives
	\begin{align}\label{eq:readout-centering}
		C_\rho^{U(g,e)}(A,B)=\bm c_A^\dagger T\bm c_B.
	\end{align}
	Equivalently, writing $U=U(g,e)$ only in the next expression,
	\begin{align}
		C_\rho^U(A,B)
		&=\Tr(\rho A^\dagger UB)-\mu_B\Tr(\rho A^\dagger U)\\
		&\quad-\mu_A^*\Tr(\rho UB)+\mu_A^*\mu_B\Tr(\rho U).
	\end{align}
	Thus subtracting the expectation values in classical postprocessing does not require changing the selected control setting.
	
	The same $\rho$ must supply all subensembles, and the offset must remain fixed across the settings in one reconstruction.
	Errors that vary between settings or between runs can instead lead to averages of complex amplitudes and are not identified with a single $C_\rho^{U(g,e)}(A,B)$ by this argument.
	The reference operations, their controlled versions, and the ancillary phase reference are assumed ideal; errors in them require an enlarged model.
	The identities above concern exact expectation values, not confidence bounds for squared sample estimates.

	\bibliography{Bib}
\end{document}